\documentclass{lmcs}

\subjclass[2012]{Theory of computation: Database theory; Theory of computation: Logic and verification; Information systems: Data model extensions}

\usepackage{booktabs}
\usepackage{array}
\usepackage{longtable}
\usepackage{amssymb}

\newcommand{\Cell}{\mathrm{Cell}}

\newcommand{\miss}{\mathord{?}}
\newcommand{\Row}{\mathrm{Row}}
\newcommand{\Tab}{\mathrm{Table}}
\newcommand{\bags}{\mathcal{M}}
\newcommand{\card}{\operatorname{card}}
\newcommand{\zero}{\mathbf{0}}
\newcommand{\bnd}{\uplus}
\newcommand{\Disj}{\mathrm{Disjoint}}
\newcommand{\opsplit}{\operatorname{split}}
\newcommand{\opunion}{\operatorname{union}}
\newcommand{\opmap}{\operatorname{flatMap}}
\newcommand{\opagg}{\operatorname{aggregate}}
\newcommand{\oppromote}{\operatorname{promote}}
\newcommand{\opdemote}{\operatorname{demote}}
\newcommand{\opunpivot}{\operatorname{unpivot}}
\newcommand{\oppivot}{\operatorname{pivotKey}}
\newcommand{\oppivotA}{\operatorname{pivotAttr}}
\newcommand{\opfib}{\operatorname{fiberMap}}
\newcommand{\opre}{\operatorname{reindexMap}}
\newcommand{\opgat}{\operatorname{gatherMap}}
\newcommand{\opbifib}{\operatorname{biFiberMap}}
\newcommand{\opinner}{\operatorname{innerJoin}}
\newcommand{\opleft}{\operatorname{leftJoin}}
\newcommand{\lean}[1]{\texttt{#1}}

\begin{document}

\title[Split safety for tabular data handling]{Split Safety for Tabular Data
  Handling:\texorpdfstring{\\}{ }An Algebra and a Completeness Theorem}

\author[P.~G.~F.~Zeferino]{Paulo Giovani de Faria Zeferino}[a,b,c]
\author[F.~A.~N.~Verri]{Filipe Alves Neto Verri\lmcsorcid{0000-0002-8240-5129}}[a,b,d]
\author[M.~G.~Quiles]{Marcos Gon\c{c}alves Quiles\lmcsorcid{0000-0001-8147-554X}}[b]

\address{Instituto Tecnol\'ogico de Aeron\'autica (ITA), S\~ao Jos\'e dos Campos, SP, Brazil}

\address{Universidade Federal de S\~ao Paulo (UNIFESP), S\~ao Jos\'e dos Campos, SP, Brazil}
\email{quiles@unifesp.br}

\address{Instituto Federal de Educa\c{c}\~ao, Ci\^encia e Tecnologia de S\~ao Paulo (IFSP), SP, Brazil}
\email{paulogiovani@ifsp.edu.br}

\address{Instituto Curvelo, Aruj\'a, SP, Brazil}
\email{filipe.verri@institutocurvelo.org.br}

\begin{abstract}

\noindent We propose a small algebra of operations on indexed tables and formalize a
property of central importance for statistical data handling, split invariance: the
requirement that an operation commute with the recombination of disjoint pieces of a
table.  Split invariance is what prevents an operation from depending on the usually
unknown way a dataset was sampled, and so it is a sufficient, machine-checkable guard
against data leakage between training and test data.  We model a table as a
key-indexed family of multisets of rows; this makes recombination a commutative monoid
and lets every result be stated without side conditions on order.  We further introduce
split safety, a refinement of split invariance that is closed under composition, which
is useful for reasoning about data pipelines.  We also
classify each operation of the algebra as split invariant, as a union homomorphism, and
as split safe, isolating the exact operations that mark each boundary.  We show that aggregation is
split invariant but not a homomorphism, and dropping a key component is a homomorphism
but not split safe.  Our main result is a completeness theorem: the key-preserving,
key-local split-invariant operations are exactly the strict fiber maps, of which row-wise
mapping and whole-group aggregation are the two basic instances; the characterization extends to
key-changing operations.  We also prove that the reshape and key-move operation pairs
are true inverses on cleanly characterized domains.  Every result in this paper has been
formally verified in Lean 4 using Mathlib.

\end{abstract}

\maketitle

\section{Introduction}
\label{sec:intro}

When data is prepared for a statistical or machine-learning task, one table is
transformed into another through a pipeline of operations: selecting columns, filtering
rows, joining sources, aggregating groups, reshaping between long and wide layouts.  Some
of these transformations are dangerous.  While preparing a dataset, if a quantity
computed from the whole dataset is used (replacing missing ages by the mean age, for
instance), then a later train/test split no longer behaves as if the halves had been
processed independently.  We say that information \emph{leaks} across the split
\cite{Kaufman2012}.  The result is a biased evaluation and usually over-optimistic conclusions.
This is
a failure well documented across published machine-learning-based science \cite{Kapoor2023}.

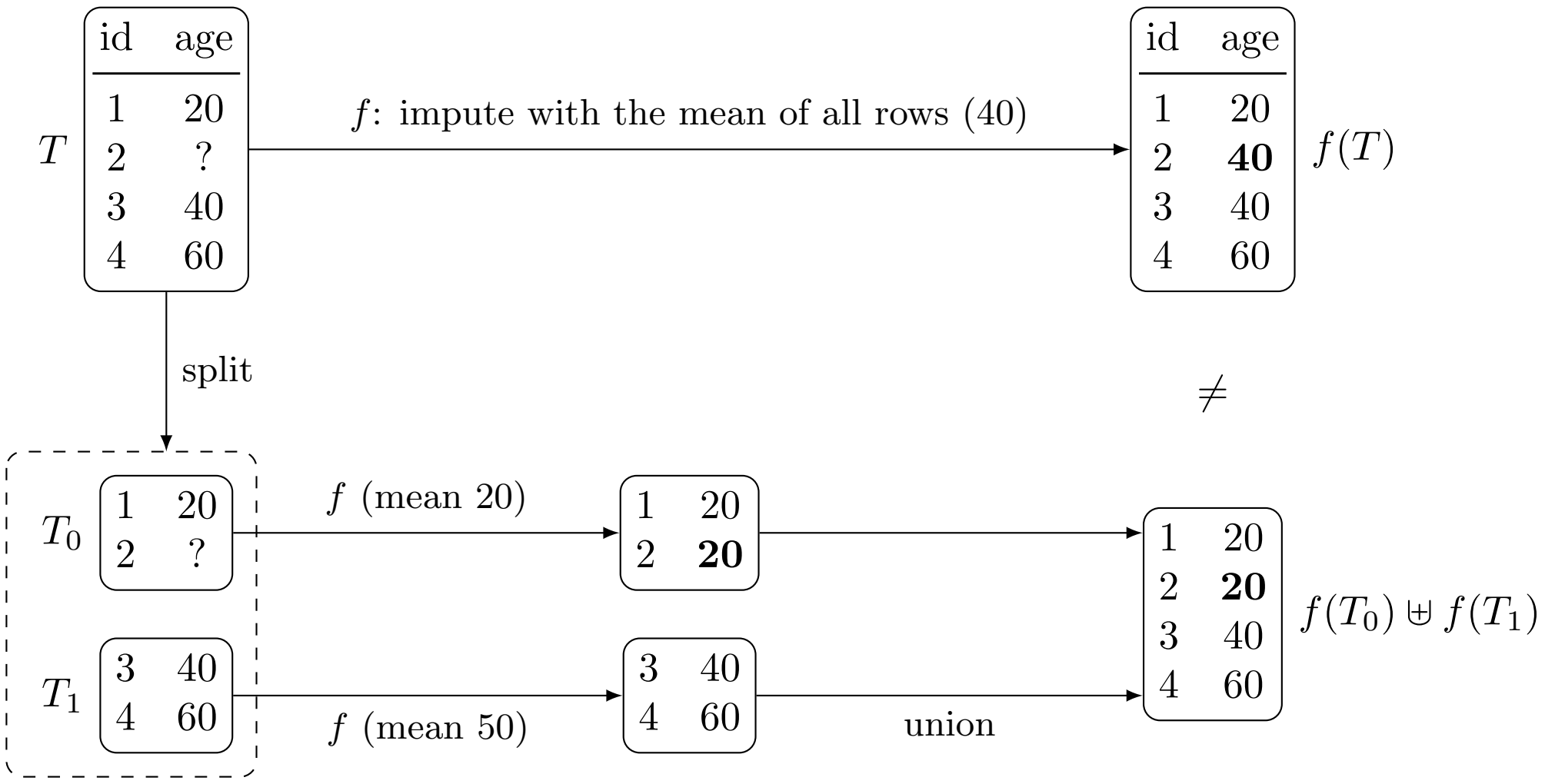
\begin{figure}
  \centering
  \newcommand{\agetab}[1]{\begin{tabular}{@{\,}cc@{\,}}#1\end{tabular}}
  \begin{tikzpicture}[
      every node/.style={font=\small},
      tbl/.style={draw, rounded corners, inner sep=2pt},
      line/.style={draw, -latex},
      lbl/.style={font=\footnotesize, midway}]
    \node[tbl] (T) at (0, 0)
      {\agetab{id & age \\ \midrule 1 & 20 \\ 2 & $\miss$ \\ 3 & 40 \\ 4 & 60}};
    \node[tbl] (fT) at (9, 0)
      {\agetab{id & age \\ \midrule 1 & 20 \\ 2 & \textbf{40} \\ 3 & 40 \\ 4 & 60}};
    \node[tbl] (T0) at (0, -3.3) {\agetab{1 & 20 \\ 2 & $\miss$}};
    \node[tbl] (T1) at (0, -4.7) {\agetab{3 & 40 \\ 4 & 60}};
    \node[tbl] (f0) at (4.5, -3.3) {\agetab{1 & 20 \\ 2 & \textbf{20}}};
    \node[tbl] (f1) at (4.5, -4.7) {\agetab{3 & 40 \\ 4 & 60}};
    \node[tbl] (U) at (9, -4)
      {\agetab{1 & 20 \\ 2 & \textbf{20} \\ 3 & 40 \\ 4 & 60}};
    \node[left] at (T.west) {$T$};
    \node[left] (l0) at (T0.west) {$T_0$};
    \node[left] at (T1.west) {$T_1$};
    \node[right] at (fT.east) {$f(T)$};
    \node[right] at (U.east) {$f(T_0) \bnd f(T_1)$};
    \draw[dashed, rounded corners]
      ([shift={(-8mm, 2mm)}]T0.north west) rectangle ([shift={(2mm, -2mm)}]T1.south east);
    \path[line] (T) -- node[lbl, above] {$f$: impute with the mean of all rows ($40$)} (fT);
    \path[line] (T) -- node[lbl, right] {split} ([yshift=2mm]T0.north);
    \path[line] (T0) -- node[lbl, above] {$f$ (mean $20$)} (f0);
    \path[line] (T1) -- node[lbl, below] {$f$ (mean $50$)} (f1);
    \path[line] (f0.east) -- (U.west |- f0.east);
    \path[line] (f1.east) -- node[lbl, below] {union} (U.west |- f1.east);
    \node at (9, -2.1) {$\neq$};
  \end{tikzpicture}
  \caption{Mean imputation is not split invariant.  Imputing the missing age with the
    mean of the whole table (top) and imputing each half of a split with its own mean
    before reuniting them (bottom) disagree at row~2: the value $40$ depends on rows of
    the other half (Proposition~\ref{prop:leak}).}
  \label{fig:impute}
\end{figure}

A clean way to phrase the danger is through the algebra of \emph{splitting} and
\emph{recombining}.  Splitting a table cuts it into two disjoint parts; union is the
inverse, gluing two disjoint parts back together.  An operation $f$ is \emph{split
invariant} when it does not matter whether it is applied before or after gluing:
\[
  f(T_0 \bnd T_1) \;=\; f(T_0) \bnd f(T_1)
  \qquad\text{for disjoint } T_0, T_1 .
\]
A split-invariant operation cannot ``see'' the split: the piece of its output computed
from one part never depends on the other part.
Figure~\ref{fig:impute} shows the opening example failing the equation.  The
property, introduced informally in the data-handling chapter of \cite{Verri2026}, is a
\emph{sufficient} condition for leakage freedom of a single operation.  It does not
compose on its own: a step that merges keys can hand overlapping tables to the next
step, outside that step's guarantee.  The refinement we call \emph{split safety}, split
invariance together with preservation of disjointness, does compose, and gives a useful
design discipline: build a pipeline out of split-safe operations and the pipeline is
safe by construction.  It is also a diagnostic: any step of a pipeline that is not split
safe is a candidate source of leakage, so the property localizes risk rather than merely
forbidding operations.  In the algebra, the mean age of the opening example can only be
computed after all rows are gathered under a single key; that key-merging step is split
invariant but does not preserve disjointness, and it is exactly where the pipeline stops
being split safe (Remark~\ref{rem:window}).

The criterion has a definite scope.  It addresses one failure mode, computing on the
whole data before a split, and it is conservative: it is sufficient but not necessary,
and it rejects some sound practices, such as fitting a scaler on the training half and
applying it to the test half.  It does not address temporal leakage or target leakage,
and its guarantee is relative to keys that identify the entities being split.
Section~\ref{sec:conclusion} discusses these limitations.

This paper makes the algebra and the property precise.  Its contributions are the
following.

\begin{enumerate}
  \item \textbf{A model and operations} (Sections~\ref{sec:model} and~\ref{sec:ops}).  We
    model a table as a key-indexed family of \emph{multisets} of rows.  Union becomes
    pointwise multiset union, which is a commutative monoid; this single design choice
    removes the bookkeeping that a list- or tuple-based model would require.  We also
    define a compact set of operations: row-wise mapping, whole-group aggregation, joins,
    key moves, reshaping, and tagged union and split.
  \item \textbf{A hierarchy of properties} (Section~\ref{sec:props}).  We study split
    invariance and split safety alongside the familiar notion of a \emph{union
    homomorphism}, which serves as a strict upper bound.  We classify each operation
    and pin down the operations that separate the levels: aggregation is split invariant
    but not a homomorphism, and dropping a key component is a homomorphism but not split
    safe.  We also prove the equational laws of the algebra and show that some operations
    are true inverses (Section~\ref{sec:laws}).
  \item \textbf{Completeness} (Section~\ref{sec:completeness}), in two senses.
    Expressively, the operations cover the generators of the bag-valued nested
    relational calculus with aggregation, the reference model that plays for us the role
    the relational calculus plays for relational completeness.  For safety, our central
    theorem characterizes the safe operations exactly: a key-preserving operation is
    split invariant and key-local (its output at a key depends only on the input at that
    key) if and only if it is a \emph{strict fiber map}, an operation that computes the
    bag at each output key from the input bag at the same key and sends the empty bag to
    the empty bag.  Row-wise mapping and whole-group aggregation are the two basic
    instances.  We extend the characterization to key-changing operations and to binary
    joins, where both tables are split.
\end{enumerate}

Every statement below is accompanied, in the formal development, by a Lean~4 theorem
\cite{Moura2021,Mathlib2020}; Table~\ref{tab:lean} in Section~\ref{sec:mech} maps each
numbered statement to the declarations that check it.  The mechanization
earned its keep early: \cite{Verri2026} claims, with a prose proof, that long-to-wide
pivoting is split invariant.  The claim is false when the spread column is part of the
key, and the attempt to formalize the proof produced the counterexample of
Proposition~\ref{prop:pivot}.  When the spread column is a non-key attribute the claim
holds, and the operation is in fact split safe (Proposition~\ref{prop:pivotattr}).

Taken together, the results turn one kind of leakage from a property of a whole pipeline,
found by inspection or at run time, into a property of its individual steps that can be
checked statically.  The classification says which operations are safe to chain, and the
characterization says that the list is complete in a precise sense: every key-preserving
operation that is split invariant and key-local is a strict fiber map.  The practical use
we foresee is indirect.  A linter, a type checker for pipelines or a query planner can
encode the classification of Table~\ref{tab:classification}; a prototype type checker
consumes these results (Section~\ref{sec:mech}), but we have not evaluated the approach
on pipelines at scale.

\section{Related work}
\label{sec:related}

The relational model \cite{Codd1970} and relational algebra \cite{Codd1972} provide the
foundational formalism for tabular data, and Codd's notion of \emph{relational
completeness} \cite{Codd1972} (a query language is complete if it expresses everything
the relational calculus does) is the template for our completeness argument: one proves
completeness relative to a fixed reference model, never in the absolute.

For data that is nested or bag-valued, the appropriate reference model is the
\emph{nested relational calculus} and the equivalent monad algebra over collection types
\cite{Buneman1995}, in the tradition of monad comprehensions \cite{Wadler1992}.  Wong's
conservative-extension theorem \cite{Wong1996}, which extends the flat case of Paredaens
and Van Gucht \cite{Paredaens1992} to sets, bags and lists at every nesting height, shows
that, at flat input and output, nesting adds no expressive power: over sets the calculus
is exactly flat relational algebra in disguise, and over bags it is the corresponding
flat bag algebra; adding an aggregation fold yields bags
with aggregates \cite{LibkinWong1997}.  We use this body of theory as our yardstick in
Section~\ref{sec:completeness}.

Homomorphisms over collection monoids are the organizing principle of the monoid
calculus of Fegaras and Maier \cite{FegarasMaier2000} and of Fegaras's monoid algebra for
distributed analytics \cite{Fegaras2017}: an operation that is a monoid
homomorphism can be evaluated shard by shard and combined.  Our union-homomorphism
property is this standard notion.  The property we introduce is weaker and, we argue,
the right one for statistics: split invariance quantifies only over \emph{disjoint}
pairs, and the gap between the two is occupied by exactly the operation (whole-group
aggregation) that homomorphism-based frameworks must treat specially.  The OLAP
literature's taxonomy of \emph{distributive}, \emph{algebraic} and \emph{holistic}
aggregates \cite{Gray1997} draws the same kind of line for the purpose of computing an
aggregate from sub-aggregates: a holistic aggregate such as the median cannot be so
computed.  Split invariance cuts differently.  Because a split never divides the
rows of one key, \emph{every} whole-group aggregate, holistic or not, is split invariant
(Proposition~\ref{prop:agg-si}); what distinguishes the levels of our hierarchy is not the
algebraic structure of the aggregate but whether the operation respects the grain at
which the data may be split.

Provenance semirings \cite{Green2007} and the why/how/where taxonomy
\cite{Buneman2001,Cheney2009} track the origins of an output tuple by detailing which
input tuples contributed to it, how they were combined, or the specific locations from
which the data was copied.  Our concern is dual: not where an output came from, but
whether an operation's output on one part depends on the rest.  The relationship is
close enough to be worth stating.  A split-invariant operation is one whose provenance
never crosses a key boundary that a split could cut; the tag carrier used by the type
checker that consumes our results (Section~\ref{sec:mech}) is a coarse where-provenance
over split sites.

Data leakage has been formulated and cataloged as a critical flaw that leads to overly
optimistic performance estimates \cite{Kaufman2012,Kapoor2023}, and tools have been
developed to find it, or related defects, in existing code.  The mlinspect library
\cite{Grafberger2022} extracts directed acyclic graphs (DAGs) from pipelines and uses
lightweight annotation propagation to detect technical bias and data distribution bugs
introduced by preprocessing.  Static analyses of notebook code detect common leakage
patterns, such as overlap, multi-test, and preprocessing leakage, by employing data-flow
analysis \cite{Yang2022}, or verify that training and test data come from disjoint and
untainted sources using abstract interpretation \cite{Drobnjakovic2024}.  These tools
analyze programs written against existing libraries.  Our contribution is a semantic
criterion on the operations themselves: a property of operations that implies leakage
freedom and composes, together with an exact characterization of the operations that
have it.

Closer to practice, several authors have formalized the operations of statistical
software.  Petersohn et al.\ \cite{Petersohn2020} distil a dataframe algebra of fourteen
operators from pandas; the tidyverse verbs \cite{Wickham2014,Wickham2019} are a widely
used informal vocabulary; LaraDB \cite{Hutchison2017} implements LARA, a minimalist
logical algebra unifying relational and linear algebra with three core operators (ext,
join, and union), with an expressiveness study of LARA provided in \cite{Barcelo2022};
and the SDTA algebra \cite{Song2021} targets statistical data transformation
specifically, the closest in aim to the present work.  These efforts largely
reverse-engineer the operations of existing software, which is valuable for
interoperability but does not by itself isolate the properties that make a
transformation statistically safe.  Our contribution beyond them is to introduce split
invariance and split safety, to study them systematically, and to prove a completeness
theorem for the safe fragment, none of which appears in the prior algebras.

\section{The data model}
\label{sec:model}

We begin with the objects the operations act on.  In this paper, a \emph{multiset} (or
\emph{bag}) over a set $X$ is a finite unordered collection of elements of $X$ with
multiplicities.  We write $\emptyset$ for the empty multiset, $\{x\}$ for the singleton,
$m \bnd m'$ for the multiset union (``add the multiplicities''), $|m|$ for the
cardinality of a multiset $m$, and $\bags(X)$ for the set of finite multisets over $X$.
Multiset union is commutative and associative with identity $\emptyset$, and $|m \bnd m'| = |m| + |m'|$.

\subsection{Tables, rows, and cells}

A table is built in three layers: cells, which may be missing; rows, which assign a cell
to each column; and the table itself, which assigns a multiset of rows to each key.

\begin{defi}[Schema, cell, row]
A \emph{schema} is a pair $(H, \sigma)$ where $H$ is a set of column names and $\sigma$
assigns to each $h \in H$ a domain $\sigma(h)$.  For a domain $\beta$, a \emph{cell} is an
element of $\Cell(\beta) = \beta \cup \{\miss\}$, where the marker $\miss$ denotes a
missing value.  A \emph{row} over $(H, \sigma)$ is a function $\rho$ assigning to each
column $h$ a cell $\rho(h) \in \Cell(\sigma(h))$; we write $\Row(H, \sigma)$ for the set of
rows.
\end{defi}

Because a row is a single function, the values it assigns to different columns are bound
together structurally: there is no separate ``which value of column $A$ goes with which
value of column $B$'' bookkeeping to keep aligned, as there would be in a column-major
encoding.

\begin{defi}[Table]
\label{def:table}
Let $K$ be a set of \emph{keys} (the values of the key columns) and $(H, \sigma)$ a
schema.  A \emph{table} $T$ assigns to each key $k \in K$ a finite multiset $T(k)$ of
rows over $(H, \sigma)$.  We call $\card_T(k) = |T(k)|$ the \emph{cardinality} of the
key $k$; a key with $\card_T(k) = 0$ is \emph{absent}, otherwise \emph{present}.  We
write $\Tab(K, H, \sigma)$ for the set of such tables, and $\zero$ for the empty table,
$\zero(k) = \emptyset$ for all $k$.
\end{defi}

The multiset $T(k)$ is the \emph{fiber} of $T$ at $k$.  It records, for one value $k$ of
the key, all the data rows sharing that key, with repetition.  Storing it as a multiset
is honest about the fact
that this collection carries no intrinsic order: any order an operation needs must be
drawn explicitly from data itself, never from storage.  Order-dependent operations
such as window functions are still expressible in the algebra (Remark~\ref{rem:window});
the point of the multiset model is that the ordering is explicit, and with
it the statistical risk such operations carry.

Two kinds of absence are genuinely different, and the operations must respect the
difference.  A missing \emph{cell} $\miss$ inside a present row records a known
observation of a known entity whose value in some column is unavailable.  An
\emph{absent key}, with $\card_T(k) = 0$, records an entity about which no observation
is held at all.  The first is missing information \emph{within} an entity we have; the
second is a \emph{missing entity}.

\begin{defi}[Hygiene predicates]
\label{def:hygiene}
A table $T$ is \emph{minimal} when every row has at least one known cell; \emph{total}
when every cell of every row is known; and \emph{functional} when $\card_T(k) \leq 1$ at
every key.
\end{defi}

Minimality rules out all-missing rows, which carry no information; it is the standing
well-formedness assumption of \cite{Verri2026} and is preserved by union and split
(Remark~\ref{rem:minimal}).  Functionality is the ``one observation per entity''
condition under which a table behaves as a relation.

\subsection{Semantics: keys, entities, and data collection}
\label{sec:semantics}

The definitions above acquire their meaning from how the key is read.  The key columns
name the \emph{observational unit} of tidy data \cite{Wickham2014}: each key is one
indivisible entity about which the table records data.  The fiber $T(k)$ is then
everything observed about that entity, each row an observation and $\card_T(k)$ the number
of observations, counted with repetition.  A table, in this reading, is a collection of
entities together with what was seen of each.

Where do absent keys come from?  We model the dataset in hand as \emph{one half of a
split} of the universe of all possible entities (Definition~\ref{def:split}): some,
usually unknown, collection mechanism decided which entities were observed and which
were left on the unseen half.  The entities we lack are not erased; they are merely on the other side of a split we did not control.
This is the reason split invariance (Section~\ref{sec:props}) is the right discipline.
An operation we can trust must give the same answer whether it runs on the whole and is
then split, or runs on each half and is then recombined: otherwise its result on the
observed half depends on the entities of the unseen half, that is, on the sampling
mechanism rather than on the data in hand.

The split also explains why entities are \emph{indivisible}.  A split routes a whole
key, with its entire fiber, to one side; it never divides the observations of a single
entity, and union only ever recombines entity sets that are disjoint.  The key therefore
declares the grain at which the data may be split, and hence the grain at which we may
reason without bias.

Choosing the key is a modeling decision with real consequences, and its two directions
trade off against each other.  The \emph{fewer} columns declared as keys, the coarser the
entity, and the more must have been collected about each one for the data to be complete
at that grain.  In return, the fiber of a present entity is rich enough that absences
within it carry information.  The \emph{more} columns declared as keys, the finer the
entity and the easier collection becomes, but the more internal structure the table
exposes to splitting, and so the fewer operations remain safe.

\begin{exa}
\label{ex:grades}
Take student grades and let the entity be a $(\text{student}, \text{subject})$ pair, so
that $T(\text{Alice}, \text{Physics})$ is the bag of $(\text{year}, \text{grade})$
observations of Alice in Physics.  If we are willing to assume the data is complete at
this grain, then a year missing from that bag means Alice did not take Physics that year,
a genuine conclusion; but the absence of the key $(\text{Alice}, \text{Biology})$ tells us
nothing, since whether Alice ever took Biology concerns a \emph{different} entity that may
simply never have been collected.  Coarsen the key to the student alone and the entity
becomes the student, with $T(\text{Alice})$ holding all of Alice's
$(\text{subject}, \text{year}, \text{grade})$ observations; completeness now licenses the
stronger conclusion of which subjects Alice ever took, but only because it demanded that
we collect more about each student.  The operations of the next sections are the tools
for moving between such grains, and split invariance is what tells us which of those
moves are safe.
\end{exa}

\section{The operations}
\label{sec:ops}

We now define the operations of the algebra.  The kernel is small: union and split, one
row-wise primitive from which the familiar verbs and the joins against a fixed table
derive, aggregation, two key moves, and two reshapes.  The row-wise primitive and
aggregation are the two named instances of a general per-key form, the fiber map, which
computes the output bag at a key from the input bag at the same key.  We count the fiber
map as part of the algebra, and defer its definition to Section~\ref{sec:fiber}, where it
is characterized; per-key verbs that are neither row-wise nor a fold of the group, such
as duplicate elimination and within-group windows, use it directly.  This section only defines the operations;
how each behaves under union is the subject of Section~\ref{sec:props}.

\subsection{Union and split}

Union puts two tables of the same type together, and a split divides one table in two.
All the properties studied later are stated in terms of these two operations.

\begin{defi}[Union]
\label{def:union}
The \emph{union} of $T_0, T_1 \in \Tab(K, H, \sigma)$ is the pointwise multiset union
\[
  (T_0 \bnd T_1)(k) \;=\; T_0(k) \bnd T_1(k).
\]
\end{defi}

\begin{prop}
\label{prop:monoid}
$(\Tab(K, H, \sigma), \bnd, \zero)$ is a commutative monoid.
\end{prop}

\begin{proof}
Each law holds at every key $k$ because $T_0(k) \bnd T_1(k)$ is a multiset union, which
is commutative and associative with identity $\emptyset$.
\end{proof}

This is the payoff of the multiset model: there is no ``preferred side'' and no
tie-breaking, so union is unconditionally a monoid.

\begin{defi}[Disjoint]
\label{def:disjoint}
Tables $T_0, T_1$ are \emph{disjoint}, written $\Disj(T_0, T_1)$, if at every key at least
one is absent: for all $k$, $T_i(k) \neq \emptyset \implies T_{1-i}(k) = \emptyset$.
\end{defi}

\begin{defi}[Split]
\label{def:split}
Given an indicator $s : K \to \{0, 1\}$, the \emph{split} of $T$ is the pair
$\opsplit_s(T) = (T_0, T_1)$ with
\[
  T_i(k) = \begin{cases} T(k) & \text{if } s(k) = i, \\ \emptyset & \text{otherwise.}
  \end{cases}
\]
\end{defi}

\begin{prop}
\label{prop:split}
The two halves of $\opsplit_s(T)$ are disjoint, and $T_0 \bnd T_1 = T$.  Conversely, if
$T_0$ vanishes on the keys with $s(k) = 1$ and $T_1$ on those with $s(k) = 0$, then
$\opsplit_s(T_0 \bnd T_1) = (T_0, T_1)$.
\end{prop}

\begin{proof}
Fix $k$ and let $i = s(k)$.  Then exactly one of $T_0(k), T_1(k)$ equals $T(k)$ and the
other is $\emptyset$, which is precisely disjointness; and their union is $T(k) \bnd
\emptyset = T(k)$.  The converse is the same computation read from the hypotheses.
\end{proof}

\begin{prop}
\label{prop:uniondisj}
$\Disj(T_0 \bnd T_1, T_2)$ holds if and only if both $\Disj(T_0, T_2)$ and
$\Disj(T_1, T_2)$ hold.
\end{prop}

\begin{proof}
Fix $k$.  Since $|T_0(k) \bnd T_1(k)| = |T_0(k)| + |T_1(k)|$, the union is empty at $k$
exactly when both $T_0(k)$ and $T_1(k)$ are, so the claim at $k$ is the distributive law
$(a \wedge b) \vee c \iff (a \vee c) \wedge (b \vee c)$.
\end{proof}

A split never cuts inside a single key's multiset: an entire key $k$, with all its
repetitions, goes to one side.  \emph{This is the fact that makes aggregation safe}
(Proposition~\ref{prop:agg-si}).  Proposition~\ref{prop:uniondisj} says that union can
only lose a disjointness fact, never create one.

\subsection{The row-wise primitive}

A great many ``verbs'' are special cases of a single primitive that rewrites each row
independently.

\begin{defi}[Flat map]
\label{def:map}
Let $\varphi$ assign to each key $k$ and row $\rho$ a finite multiset $\varphi(k, \rho)$ of
output rows.  Then
\[
  (\opmap_\varphi T)(k) \;=\; \biguplus_{\rho \in T(k)} \varphi(k, \rho),
\]
the multiset union of $\varphi(k, \rho)$ over all rows $\rho$ in $T(k)$, counted with
multiplicity.
\end{defi}

Choosing $\varphi$ recovers the familiar verbs:
\begin{itemize}
  \item \emph{selection / projection of columns}: $\varphi(k, \rho) = \{\rho{\restriction}\}$,
    a singleton with $\rho$ restricted or reindexed to the kept columns;
  \item \emph{mutation} (adding a derived column): $\varphi(k, \rho) = \{\rho^{+}\}$, a
    singleton with $\rho$ extended by the new column;
  \item \emph{filtering}: $\varphi(k, \rho) = \{\rho\}$ if the predicate holds, and
    $\emptyset$ otherwise (the row is dropped);
  \item \emph{expansion}: a multiset of several rows, as when each present cell of a
    wide row becomes its own row holding the column name and the value, under the same
    key $k$ (the unpivot of Definition~\ref{def:reshape} instead moves the name into the
    key).
\end{itemize}

We will use repeatedly the following elementary fact about multisets, which says that
flat-mapping distributes over union.

\begin{lem}[Distributivity of flat map]
\label{lem:mapadd}
For multisets $a, b$ and any $\varphi$,
\[
  \biguplus_{\rho \in a \bnd b} \varphi(\rho)
  \;=\;
  \Bigl(\biguplus_{\rho \in a} \varphi(\rho)\Bigr) \bnd \Bigl(\biguplus_{\rho \in b} \varphi(\rho)\Bigr).
\]
\end{lem}

\begin{proof}
The left side unions $\varphi(\rho)$ once for each occurrence of $\rho$ in $a \bnd b$.
Each occurrence is an occurrence in $a$ or in $b$, and the multiplicities add, so the
same terms appear on the right.
\end{proof}

\subsection{Joins against a fixed table}

In a data-preparation pipeline a join usually enriches the data at hand from a fixed
reference table, so we treat the right-hand table as a parameter.

\begin{defi}[Left and inner join]
\label{def:join}
Let $\mathrm{key} : K \to U$ project a left key to a shared index, and let $T \in
\Tab(K, H, \sigma)$ and $R \in \Tab(U, G, \tau)$, with the columns $G$ of $R$ disjoint
from the columns $H$ of $T$.  We write $\rho \oplus r$ for the combined row and
$\rho \oplus \miss_G$ for $\rho$ padded with all-missing right columns.  The \emph{left
join} $\opleft(T, R)$ keeps each left row, pairing it with every matching right row, or
with $\miss_G$ when there is no match.  The \emph{inner join} $\opinner(T, R)$ is the
same except that an unmatched left row is dropped.  Formally,
\begin{align*}
  \opinner(T, R)(k) &= \biguplus_{\rho \in T(k)} \; \biguplus_{r \in R(\mathrm{key}(k))}
    \{\rho \oplus r\}, \\
  \opleft(T, R)(k) &= \biguplus_{\rho \in T(k)} \mathrm{pad}(\rho, R(\mathrm{key}(k))),
\end{align*}
where $\mathrm{pad}(\rho, m) = \{\rho \oplus \miss_G\}$ if $m = \emptyset$ and
$\mathrm{pad}(\rho, m) = \biguplus_{r \in m} \{\rho \oplus r\}$ otherwise.
An unmatched left row is dropped by the inner join because the inner union then
ranges over $R(\mathrm{key}(k)) = \emptyset$ and is empty; $\mathrm{pad}$ replaces
exactly this case by the single padded row.
\end{defi}

With $R$ fixed, both joins are instances of $\opmap$: the per-row function looks up
$R(\mathrm{key}(k))$ and returns the (possibly empty) multiset of combined rows.  So all
the properties we prove for $\opmap$ apply to them for free; the binary form, in which
both tables are split, is treated in Section~\ref{sec:binary}.

\subsection{Aggregation}

Aggregation replaces the rows at each key by a single summary row.

\begin{defi}[Aggregate]
\label{def:agg}
Let $g$ assign to each key $k$ and nonempty multiset $m$ of rows a single output row
$g(k, m)$.  Then
\[
  (\opagg_g T)(k) =
  \begin{cases}
    \{\,g(k, T(k))\,\} & \text{if } T(k) \neq \emptyset, \\
    \emptyset & \text{otherwise.}
  \end{cases}
\]
\end{defi}

Unlike $\opmap$, the function $g$ sees the \emph{whole} bag at a key, not one row at a
time.  This is the crucial difference, and it is exactly why aggregate sits where it does
in the hierarchy of Section~\ref{sec:props}.  Note that $g$ is arbitrary: nothing is
assumed about its algebraic structure.

\subsection{Key moves}

The key determines the observational unit.  Two operations change it, by moving a column
into the key or out of it.

\begin{defi}[Promote, demote]
\label{def:keymoves}
\emph{Promote} turns a column $h$ with finite domain $D = \sigma(h)$ into part of the
key.  The new key set is $K \times D$, and the rows at $(k, d)$ are the rows of $T(k)$
with $\rho(h) = d$, with that column dropped; rows with $\rho(h) = \miss$ are dropped,
since a key must be total.  \emph{Demote} is the reverse move: it drops a finite key
component $D$, turning it into a column $h$ with domain $D$.  The rows of all keys
$(k, d)$ are merged into the single new key $k$, each tagged with its value $d$ at $h$:
\[
  (\opdemote T)(k) = \biguplus_{d \in D} \bigl(T(k, d) \text{ tagged with } d\bigr).
\]
\end{defi}

Promote is the \emph{ungrouping} and demote the \emph{projection} of \cite{Verri2026}; the
names here emphasize the direction of the move.  Promote is the flatten of the nested
relational calculus, demote its nest.

\subsection{Reshaping}

Reshaping moves information between the column names and the key: a wide table has one
column per name, and a long table has one key per name.

\begin{defi}[Unpivot, pivot]
\label{def:reshape}
Fix a finite name set $N$ and a value domain $V$.  For a wide table
$T \in \Tab(K, N, n \mapsto V)$ with one column per name, \emph{unpivot} sends each
\emph{present} cell to its own long row,
\[
  (\opunpivot T)(k, n) \;=\;
  \biguplus_{\rho \in T(k)}
  \begin{cases}
    \{\, \ast \mapsto \rho(n) \,\} & \text{if } \rho(n) \neq \miss, \\
    \emptyset & \text{if } \rho(n) = \miss ,
  \end{cases}
\]
contributing nothing for a missing cell (\emph{drop semantics}).  For a long table
$L \in \Tab(K \times N, \{\ast\}, \ast \mapsto V)$, \emph{pivot} gathers one wide row per
present residual key,
\[
  (\oppivot L)(k) \;=\;
  \begin{cases}
    \emptyset & \text{if every } L(k, n) = \emptyset, \\
    \{\rho\} & \text{otherwise},
  \end{cases}
\]
where $\rho(n)$ is the value at $\ast$ of the single row in $L(k, n)$, and $\miss$ if
$L(k, n) = \emptyset$.  This reading is unambiguous when each $(k, n)$ holds at most one
row, that is, when $L$ is functional (Definition~\ref{def:hygiene}).  When $L(k, n)$
holds several rows, we let $\rho(n)$ be the value of one of them, selected by a fixed
choice that depends only on $L(k, n)$; the results below that assume functionality do
not depend on this choice, and the others hold for any such choice.
\end{defi}

A \emph{keep-missing} variant of unpivot, written $\opunpivot_{\miss}$, emits a long row
holding $\miss$ for a missing cell, so that
$(\opunpivot_{\miss} T)(k, n) = \biguplus_{\rho \in T(k)} \{\, \ast \mapsto \rho(n) \,\}$;
the formal development contains it as \lean{unpivotKeepMissing}.  It satisfies fewer laws
(Section~\ref{sec:laws}), and the drop variant (\lean{unpivot}) is the one we mean by
$\opunpivot$ throughout.

The pivot above spreads a name that is part of the key.  A second form of pivot takes the
name as an ordinary column instead.

\begin{defi}[Pivot on an attribute]
\label{def:pivotattr}
Let $T$ be a table over the key set $K$ with two columns, $\mathsf{val}$ of domain $V$ and
$\mathsf{name}$ of domain $N$.  \emph{Pivot on an attribute} gathers the bag at each
present key into one wide row,
\[
  (\oppivotA T)(k) \;=\;
  \begin{cases}
    \emptyset & \text{if } T(k) = \emptyset, \\
    \{\rho\} & \text{otherwise},
  \end{cases}
\]
where $\rho(n)$ is the cell at $\mathsf{val}$ of the row of $T(k)$ whose cell at
$\mathsf{name}$ is $n$, and $\miss$ if $T(k)$ has no such row.  This is well defined when
$T(k)$ holds at most one row per name.  When several rows of $T(k)$ carry the name $n$,
we let $\rho(n)$ be the value of one of them, selected by a fixed choice that depends only
on the multiset of those rows; no result below depends on this choice.
\end{defi}

The result is a table in $\Tab(K, N, n \mapsto V)$, the same type as the result of
$\oppivot$.  A row whose name is missing is never read, although it makes its key present.
In particular, a key whose rows all have a missing name yields an all-missing wide row,
so $\oppivotA$ does not preserve minimality.

\subsection{Tagged union and split}

To make union reversible we record each row's source in a fresh column.

\begin{defi}[Tagged union and split]
\label{def:tagged}
Given source labels $s_0 \neq s_1$, the \emph{tagged union} of $T_0, T_1$ unions the two
tables after stamping every row of $T_i$ with $s_i$ in a new column.  The \emph{tagged
split} parameterized by a label $s$ keeps the rows whose tag equals $s$, dropping the
tag.
\end{defi}

\begin{prop}[Tagged split inverts tagged union]
\label{prop:tagged}
Splitting a tagged union of $T_0, T_1$ by $s_0$ returns $T_0$, and by $s_1$ returns $T_1$.
\end{prop}

\begin{proof}
Tagged union is a flat map (stamp the tag) on each table followed by union, and tagged
split by $s_0$ is a flat map that keeps the rows tagged $s_0$ and untags them.  By
Lemma~\ref{lem:mapadd}, the split distributes over the union at each key.  The rows
coming from $T_0$ carry $s_0$ and survive, untagged back to their originals, so that part
is $T_0$; the rows coming from $T_1$ carry $s_1 \neq s_0$ and are dropped, so that part
is $\zero$.  The case of $s_1$ is symmetric.
\end{proof}

\section{Split invariance and its relatives}
\label{sec:props}

We now make the central property of this work precise and place each operation with respect to it.
Operations may change values, the schema, and even the key type.  We study how they interact
with union.

\begin{defi}[The three properties]
\label{def:props}
Let $f : \Tab(K, H, \sigma) \to \Tab(K', H', \sigma')$.
\begin{itemize}
  \item $f$ is \emph{split invariant} if $f(T_0 \bnd T_1) = f(T_0) \bnd f(T_1)$ for
    all \emph{disjoint} $T_0, T_1$.
  \item $f$ is a \emph{union homomorphism} if the same equation holds for
    \emph{all} $T_0, T_1$, disjoint or not.
  \item $f$ \emph{preserves disjointness} if $f(T_0), f(T_1)$ are disjoint
    whenever $T_0, T_1$ are.
  \item $f$ is \emph{split safe} if it both preserves disjointness and is
    split invariant.
\end{itemize}
\end{defi}

Split invariance and split safety are the two notions we introduce formally; the homomorphism
property is the standard notion of a monoid homomorphism, included as a strict upper
bound.  Split invariance is the property of interest: the operation distributes over the
union of disjoint tables.  A union homomorphism is strictly stronger.  Split safety is what
we need to chain operations.

\begin{prop}
\label{prop:bh-si}
Every union homomorphism is split invariant.
\end{prop}

\begin{proof}
Disjointness is just an extra hypothesis; a homomorphism satisfies the equation with or
without it.
\end{proof}

\begin{thm}[Closure under composition]
\label{thm:comp}
The identity is split safe, and if $f$ and $g$ are split safe and composable, then
$g \circ f$ is split safe.
\end{thm}

\begin{proof}
Let $T_0, T_1$ be disjoint.  For disjointness preservation: $f(T_0), f(T_1)$ are disjoint
because $f$ preserves disjointness, and then $g(f(T_0)), g(f(T_1))$ are disjoint because
$g$ does.  For split invariance, we compute
\[
  g\bigl(f(T_0 \bnd T_1)\bigr)
  = g\bigl(f(T_0) \bnd f(T_1)\bigr)
  = g\bigl(f(T_0)\bigr) \bnd g\bigl(f(T_1)\bigr),
\]
where the first equality is split invariance of $f$, and the second is split invariance
of $g$ applied to the \emph{disjoint} pair $f(T_0), f(T_1)$.  The last step is exactly
why bare split invariance is not enough: $g$'s guarantee needs its inputs disjoint, which
is what $f$'s disjointness preservation supplies.
\end{proof}

Theorem~\ref{thm:comp} is the reason for isolating split safety: a whole pipeline of
split-safe operations is split safe, hence split invariant, so applying the pipeline
between a split and a union equals applying it to the full table.

\subsection{Flat map is a union homomorphism}

We start with the row-wise primitive, which sits at the top of the hierarchy: it satisfies
the strongest of the three properties.

\begin{prop}
\label{prop:map}
For any $\varphi$, $\opmap_\varphi$ is a union homomorphism, hence split invariant; it
preserves disjointness; hence it is split safe.
\end{prop}

\begin{proof}
Fix tables $T_0, T_1$ and a key $k$.  Then
\[
  (\opmap_\varphi(T_0 \bnd T_1))(k)
  = \biguplus_{\rho \in T_0(k) \bnd T_1(k)} \varphi(k, \rho)
  = \Bigl(\biguplus_{\rho \in T_0(k)} \varphi(k, \rho)\Bigr)
    \bnd \Bigl(\biguplus_{\rho \in T_1(k)} \varphi(k, \rho)\Bigr),
\]
using Definition~\ref{def:union} and then Lemma~\ref{lem:mapadd}.  The right side is the
union of the two flat maps at $k$.  As $k$ was arbitrary, the two tables are equal; no
disjointness was used.  If $T_1(k) = \emptyset$ then
$(\opmap_\varphi T_1)(k) = \emptyset$, so disjointness is preserved.
\end{proof}

Consequently selection, mutation, filtering, both joins, unpivot, promote, and the tagged
operations, all being flat maps or built from them, are union homomorphisms and split
safe; the formal development records the join, promote and unpivot cases separately
(Table~\ref{tab:lean}).  Note that the fixed-right inner join settles, in unary
form, the question left open in \cite{Verri2026} about inner-join split invariance; the
binary form, in which both tables are split, is settled in
Section~\ref{sec:binary}.

\subsection{Aggregate is split invariant but not a homomorphism}

This is the most instructive case, and the one where the multiset model and the ``split
never breaks a key'' fact do real work.

\begin{prop}
\label{prop:agg-si}
For any $g$, $\opagg_g$ is split invariant and preserves disjointness, hence is split
safe.
\end{prop}

\begin{proof}
Let $T_0, T_1$ be disjoint and fix a key $k$.  By disjointness one of $T_0(k), T_1(k)$ is
empty; assume $T_1(k) = \emptyset$ (the other case is symmetric).  Then
$T_0(k) \bnd T_1(k) = T_0(k)$, so the left-hand side is
\[
  (\opagg_g(T_0 \bnd T_1))(k)
  = \begin{cases} \{g(k, T_0(k))\} & T_0(k) \neq \emptyset \\
    \emptyset & T_0(k) = \emptyset. \end{cases}
\]
On the right-hand side, $(\opagg_g T_1)(k) = \emptyset$ because $T_1(k) = \emptyset$, and
$(\opagg_g T_0)(k)$ is the same case expression as above; their union adds $\emptyset$
and so equals it.  Hence both sides agree at $k$, and the empty output at $k$ from $T_1$
gives disjointness preservation.
\end{proof}

The proof turns entirely on the fact that a split hands aggregate the \emph{whole} bag at
each key: $g$ is never applied to a fragment.  Nothing was assumed about $g$.  In our model
the key fixes which level is the observational unit, and this choice governs how operations
behave.  The risk therefore does not lie in the aggregation function but in any operation
that changes the key, that is, the observational unit.

\begin{rem}[Holistic aggregates]
\label{rem:holistic}
In the taxonomy of \cite{Gray1997}, a \emph{holistic} aggregate such as the median cannot
be computed from sub-aggregates of a partition of its input.  Proposition~\ref{prop:agg-si}
nevertheless applies to the median, because the partition induced by a split never
divides the input of any one aggregate.  Split invariance is therefore orthogonal to
decomposability: what it tracks is respect for the grain at which the data may be split,
not the algebraic structure of the aggregate.  Decomposability returns as a further
refinement in Section~\ref{sec:conclusion}.
\end{rem}

Contrast Proposition~\ref{prop:agg-si} with what happens when the two tables are
\emph{not} disjoint.

\begin{prop}
\label{prop:agg-notbh}
$\opagg_g$ is not, in general, a union homomorphism.
\end{prop}

\begin{proof}
Take $K = H = \{\ast\}$ a one-point key and column, and let $T_0 = T_1$ be the table with
a single row at the only key, so $T_0(\ast) = T_1(\ast) = \{\rho\}$ for some fixed row
$\rho$.  These are \emph{not} disjoint.  Then $(T_0 \bnd T_1)(\ast) = \{\rho, \rho\}$ has
cardinality $2$, so $(\opagg_g(T_0 \bnd T_1))(\ast)$ is a single aggregated row, of
cardinality $1$.  But $(\opagg_g T_0 \bnd \opagg_g T_1)(\ast)$ is the union of two
singletons, of cardinality $2$.  Since $1 \neq 2$, the homomorphism equation fails.
\end{proof}

So aggregate is the operation that \emph{separates} split invariance from the stronger
homomorphism property.  Folding a group is safe against splits, which never split a
group, but not against arbitrary unions, which can.

\subsection{Demote is a homomorphism but not split safe}

Demote behaves in the opposite way to aggregate.  It tags rows and merges keys, both of
which distribute over union, so it is a union homomorphism; but it does not preserve
disjointness, and hence is not split safe.  This illustrates the risk of changing the
observational unit.

\begin{prop}
\label{prop:proj-bh}
$\opdemote$ is a union homomorphism.
\end{prop}

\begin{proof}
At each output key $k$, $\opdemote(T)(k)$ is a sum over $d \in D$ of the rows of $T(k, d)$,
each tagged with $d$.  Both tagging (a flat map) and the finite sum $\biguplus_d$
distribute over the pointwise union $T_0(k, d) \bnd T_1(k, d)$, so
$\opdemote(T_0 \bnd T_1)(k) = \opdemote(T_0)(k) \bnd \opdemote(T_1)(k)$.
\end{proof}

\begin{prop}
\label{prop:proj-notpd}
$\opdemote$ does not preserve disjointness, hence is not split safe.
\end{prop}

\begin{proof}
Let $K = \{\ast\}$ and $D = \{0, 1\}$, and take
\[
  T_0(\ast, 0) = \{\rho\}, \quad T_0(\ast, 1) = \emptyset, \qquad
  T_1(\ast, 0) = \emptyset, \quad T_1(\ast, 1) = \{\rho\}.
\]
At every key $(\ast, d)$ at most one of $T_0, T_1$ is nonempty, so $T_0, T_1$ are
disjoint.  But $\opdemote(T_0)(\ast)$ contains the row from $d = 0$ and
$\opdemote(T_1)(\ast)$ contains the row from $d = 1$, so both are nonempty at the single
output key $\ast$: the results are \emph{not} disjoint.
\end{proof}

Proposition~\ref{prop:proj-notpd} is exactly the source of statistical bias.  Because
demote does not preserve disjointness, a pipeline such as $\opagg_g \circ \opdemote$
feeds aggregate two overlapping tables, where its guarantee does not hold; this is the
formal counterpart of changing the observational unit before aggregating and thereby
leaking across a split.  Propositions~\ref{prop:agg-notbh} and~\ref{prop:proj-notpd}
together place the classic leak, ``average after collapsing the key'', as the
composition of a safe operation with the one that breaks its precondition.

\begin{rem}[Window functions, and why their risk is explicit]
\label{rem:window}
An order-dependent computation, such as a cumulative sum within a group ordered by date,
is expressed in our algebra by gathering each group into a single bag and operating on
that bag.  Concretely: demote the key columns other than the grouping column, so that each
group becomes the whole bag at one key; apply a strict fiber map
(Definition~\ref{def:fiber}) whose per-group function reads the chosen column, sorts the
bag by it, and computes the window, attaching the result to each row as a new column;
then promote back to the original key.  Neither primitive suffices for the middle step: a
flat map sees one row at a time, and an aggregate returns a single row per group.  The ordering is thus
imposed \emph{from a data column}, inside the per-group step, exactly as
Section~\ref{sec:model} demands.

The instructive part is \emph{where} this lands in our hierarchy.  When the grouping
column already \emph{is} the key, no gathering is needed: the per-group step is a single
key-local operation, which is split safe, and the window is safe.  But when the grouping
is coarser than the key, the pipeline must route through demote, which is split invariant
but \emph{not} split safe (Proposition~\ref{prop:proj-notpd}).  So window functions are
not excluded; they are expressible, and the algebra makes their risk \emph{explicit and
localized}: the danger appears precisely as the one non-split-safe step the pipeline is
forced to take.  This is far more useful than forbidding the operation outright.
\end{rem}

\subsection{Pivot on a key fails split invariance; pivot on an attribute is safe}

Reshaping gives the last separating example.  Whether pivot is safe depends on where the
spread column lives: in the key or among the attributes.

\begin{prop}
\label{prop:pivot}
$\oppivot$ is not split invariant, and it does not preserve disjointness.
\end{prop}

\begin{proof}
Let $K = \{\ast\}$ and $N = \{0, 1\}$, and split a long table by name: $T_0$ holds the
value at $(\ast, 0)$ and $T_1$ the value at $(\ast, 1)$.  They are disjoint.  Pivoting the
union gives one wide row at $\ast$ with both cells present; pivoting each half gives a
wide row with one cell present and one missing, and the union of the two results has
cardinality $2$ at $\ast$.  Both pivoted halves are present at $\ast$, so they are not
disjoint.
\end{proof}

\begin{figure}
  \centering
  \newcommand{\pvtab}[2]{\begin{tabular}{@{\,}#1@{\,}}#2\end{tabular}}
  \begin{tikzpicture}[
      every node/.style={font=\footnotesize},
      tbl/.style={draw, rounded corners, inner sep=2pt},
      line/.style={draw, -latex},
      lbl/.style={font=\scriptsize, midway}]
    \node[anchor=west] at (-1.1, 2.0) {(a) name in the key, $f = \oppivot$};
    \node[tbl] (L) at (0, 0)
      {\pvtab{cc|c}{id & name & val \\ \hline 1 & a & 5 \\ 1 & b & 7 \\ 2 & a & 6 \\ 2 & b & 8}};
    \node[tbl] (L0) at (3.0, 0.8) {\pvtab{cc|c}{1 & a & 5 \\ 2 & a & 6}};
    \node[tbl] (L1) at (3.0, -0.8) {\pvtab{cc|c}{1 & b & 7 \\ 2 & b & 8}};
    \node[tbl] (P0) at (6.3, 0.8)
      {\pvtab{c|cc}{id & a & b \\ \hline 1 & 5 & $\miss$ \\ 2 & 6 & $\miss$}};
    \node[tbl] (P1) at (6.3, -0.8)
      {\pvtab{c|cc}{id & a & b \\ \hline 1 & $\miss$ & 7 \\ 2 & $\miss$ & 8}};
    \node[tbl] (U) at (9.5, 0)
      {\pvtab{c|cc}{id & a & b \\ \hline 1 & 5 & $\miss$ \\ 1 & $\miss$ & 7 \\
        2 & 6 & $\miss$ \\ 2 & $\miss$ & 8}};
    \node[tbl] (D) at (12.3, 0)
      {\pvtab{c|cc}{id & a & b \\ \hline 1 & 5 & 7 \\ 2 & 6 & 8}};
    \node at (10.95, 0) {$\neq$};
    \node[above] at (L.north) {$L$};
    \node[above] at (L0.north) {$L_0$};
    \node[below] at (L1.south) {$L_1$};
    \node[below] at (U.south) {$f(L_0) \bnd f(L_1)$};
    \node[below] at (D.south) {$f(L)$};
    \path[line] (L.east) -- node[lbl, above, sloped] {split} (L0.west);
    \path[line] (L.east) -- (L1.west);
    \path[line] (L0) -- node[lbl, above] {$f$} (P0);
    \path[line] (L1) -- node[lbl, above] {$f$} (P1);
    \path[line] (P0.east) -- node[lbl, above, sloped] {union} (U.west);
    \path[line] (P1.east) -- (U.west);
    \begin{scope}[yshift=-4.7cm]
      \node[anchor=west] at (-1.1, 2.0) {(b) name as an attribute, $f = \oppivotA$};
      \node[tbl] (T) at (0, 0)
        {\pvtab{c|cc}{id & name & val \\ \hline 1 & a & 5 \\ 1 & b & 7 \\ 2 & a & 6 \\ 2 & b & 8}};
      \node[tbl] (T0) at (3.0, 0.8) {\pvtab{c|cc}{1 & a & 5 \\ 1 & b & 7}};
      \node[tbl] (T1) at (3.0, -0.8) {\pvtab{c|cc}{2 & a & 6 \\ 2 & b & 8}};
      \node[tbl] (Q0) at (6.3, 0.8) {\pvtab{c|cc}{id & a & b \\ \hline 1 & 5 & 7}};
      \node[tbl] (Q1) at (6.3, -0.8) {\pvtab{c|cc}{id & a & b \\ \hline 2 & 6 & 8}};
      \node[tbl] (V) at (9.5, 0)
        {\pvtab{c|cc}{id & a & b \\ \hline 1 & 5 & 7 \\ 2 & 6 & 8}};
      \node[tbl] (E) at (12.3, 0)
        {\pvtab{c|cc}{id & a & b \\ \hline 1 & 5 & 7 \\ 2 & 6 & 8}};
      \node at (10.95, 0) {$=$};
      \node[above] at (T.north) {$T$};
      \node[above] at (T0.north) {$T_0$};
      \node[below] at (T1.south) {$T_1$};
      \node[below] at (V.south) {$f(T_0) \bnd f(T_1)$};
      \node[below] at (E.south) {$f(T)$};
      \path[line] (T.east) -- node[lbl, above, sloped] {split} (T0.west);
      \path[line] (T.east) -- (T1.west);
      \path[line] (T0) -- node[lbl, above] {$f$} (Q0);
      \path[line] (T1) -- node[lbl, above] {$f$} (Q1);
      \path[line] (Q0.east) -- node[lbl, above, sloped] {union} (V.west);
      \path[line] (Q1.east) -- (V.west);
    \end{scope}
  \end{tikzpicture}
  \caption{The same data pivoted with the name in the key and with the name as an
    attribute.  The vertical rule separates the key columns from the others.  (a)~A
    split may cut the name component of the key; each half then pivots to rows with a
    missing cell, and their union holds two rows per id where the pivot of the whole
    table holds one (Proposition~\ref{prop:pivot}).  (b)~A split can only separate ids,
    so the rows of one id stay together and the two sides agree
    (Proposition~\ref{prop:pivotattr}).}
  \label{fig:pivot}
\end{figure}
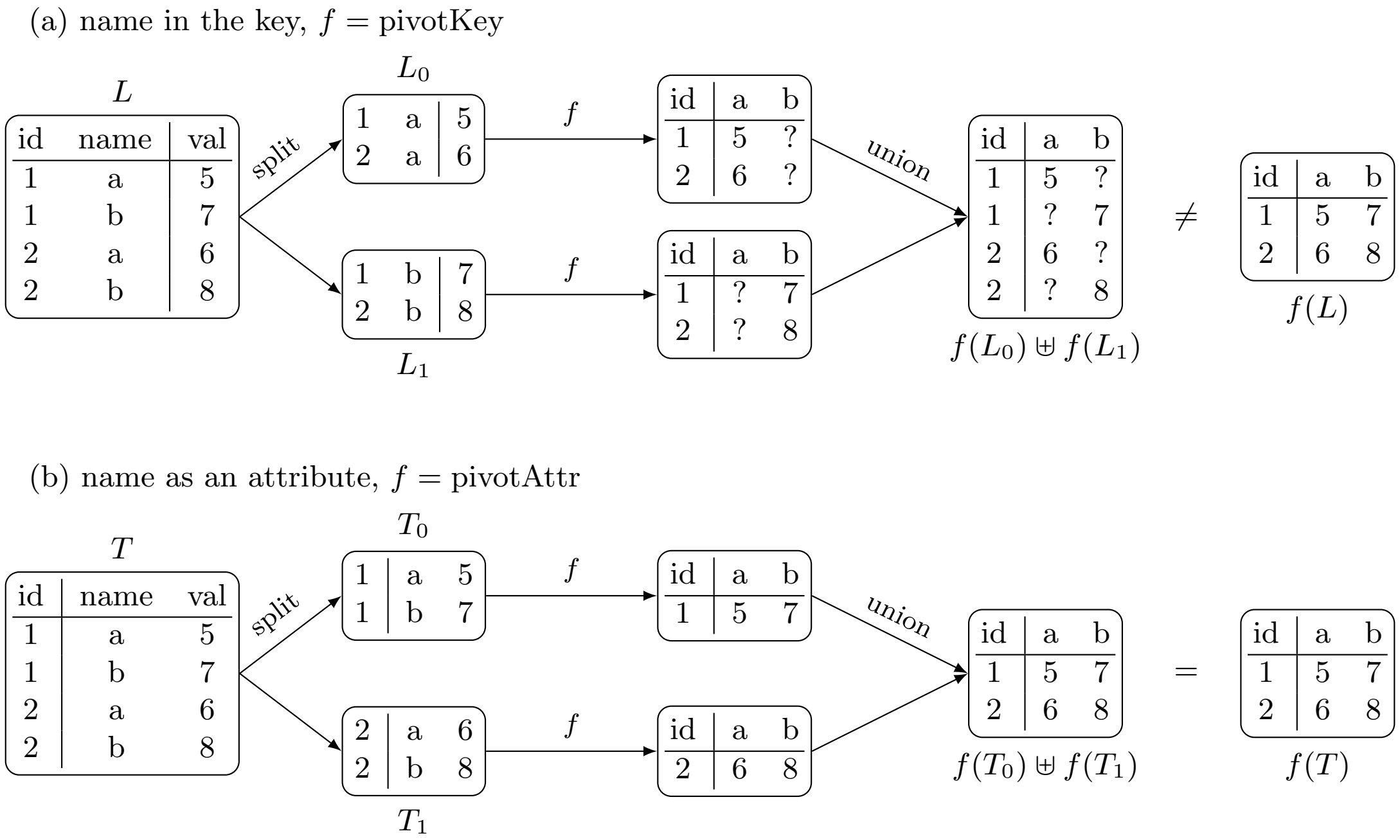

The failure is tied to pivot spreading a column that is part of the \emph{key}: a split
can cut that column (Figure~\ref{fig:pivot}).  The published prose proof of the contrary claim \cite{Verri2026}
considered only splits on the residual key $K$, and the attempt to mechanize it produced
the counterexample above.  The same reshape becomes split safe once the spread column
\emph{name} is a non-key \emph{attribute}, so that the table is indexed by the residual
key and the $(\text{value}, \text{name})$ pairs live in the bag at each key.  This is the
operation $\oppivotA$ of Definition~\ref{def:pivotattr}.

\begin{prop}
\label{prop:pivotattr}
$\oppivotA$ is split invariant and preserves disjointness, hence is split safe, but it is
not a union homomorphism.  Moreover, if each present key of $T$ holds exactly one row per name $n \in N$ and no other
row, then
\[
  T \;=\; \opdemote\bigl(\opunpivot_{\miss}(\oppivotA(T))\bigr),
\]
where the value column $\ast$ and the tag column produced by demote are identified with
$\mathsf{val}$ and $\mathsf{name}$.
\end{prop}

\begin{proof}
The argument for split safety is that of Proposition~\ref{prop:agg-si}.  By
Definition~\ref{def:pivotattr}, $(\oppivotA T)(k)$ is determined by the bag $T(k)$ alone,
and is empty when $T(k)$ is empty.  Let $T_0, T_1$ be disjoint and fix $k$; by disjointness
one of the two bags is empty, say $T_1(k) = \emptyset$.  Then
$(T_0 \bnd T_1)(k) = T_0(k)$, so
\[
  (\oppivotA(T_0 \bnd T_1))(k) = (\oppivotA T_0)(k)
  = (\oppivotA T_0)(k) \bnd (\oppivotA T_1)(k),
\]
which is split invariance.  For disjointness, $(\oppivotA T_i)(k)$ is nonempty only when
$T_i(k)$ is, so at most one of the two outputs is present at $k$.

For the failure of the homomorphism property, take $K = \{\ast\}$ and $N = \{0, 1\}$, and
let $T_0$ hold one row named $0$ and $T_1$ one row named $1$ at $\ast$.  Pivoting each
table gives one wide row, so the union of the results has cardinality $2$ at $\ast$,
while pivoting $T_0 \bnd T_1$ gives a single wide row.

For the equation, fix $k$.  If $T(k) = \emptyset$, pivot returns $\emptyset$ at $k$,
$\opunpivot_{\miss}$ emits nothing at any $(k, n)$, and demote merges empty bags.  Otherwise, by
hypothesis $T(k)$ consists of exactly one row for each $n \in N$, with value cell $c_n$
and name $n$.  Pivot returns the single wide row $\rho$ with $\rho(n) = c_n$, since
exactly one row carries the name $n$.  The keep-missing unpivot emits the single row
$\ast \mapsto c_n$ at each $(k, n)$, whether or not $c_n$ is known, and demote merges
these bags into the key $k$, tagging the row from $(k, n)$ with $n$.  The result is one
row with value $c_n$ and name $n$ for each $n \in N$, which is $T(k)$.
\end{proof}

The keep-missing variant is needed here: with the drop variant a missing value $c_n$ would
emit no long row, and the equation would hold only on tables whose values are all known.
Like aggregate, $\oppivotA$ fails the homomorphism property because it reads the whole bag
at a key.

Reversibility has an explicit price.  Recovering the attribute-long table from the wide
one means putting \emph{name} back into the key, which is unpivot, and then taking it
back out, which is demote; of these steps only demote is not split safe.  So the pivot
itself is safe, the lone unsafe step is the regrouping needed to invert it, and the risk
is localized there, exactly as for window functions.  The risk of pivoting on a key
column lies in the preceding demote, not in the reshape itself.

\begin{rem}[Minimality]
\label{rem:minimal}
It is natural to require that tables contain no all-missing row.  This is minimality
(Definition~\ref{def:hygiene}), and we verify that union and split preserve
it, so the assumption is stable under splitting and recombining.  The other operations
need not preserve it: a flat map that projects away the known cells of a row, or a pivot
on an attribute applied to rows with a missing name (Definition~\ref{def:pivotattr}),
produces an all-missing row.  Where a result needs minimality, it is stated as a
hypothesis.
\end{rem}

\subsection{Summary of the classification}

Table~\ref{tab:classification} summarizes the classification.  Aggregate and demote mark
the two boundaries, and pivot on a key fails everything.  The three separating examples,
together with the two of Section~\ref{sec:necessity}, form an independence matrix in
which no hypothesis of the main theorem is redundant.

\begin{table}
  \centering
  \caption{Classification of the operations.  Each entry is a theorem of the formal
    development or follows from one, since a union homomorphism is split invariant and
    split safety is split invariance plus disjointness preservation.}
  \label{tab:classification}
  \small
  \begin{tabular}{lcccc}
    \toprule
    operation & hom. & split inv. & pres.\ disj. & split safe \\
    \midrule
    flatMap and its derived verbs & yes & yes & yes & yes \\
    leftJoin, innerJoin (right fixed) & yes & yes & yes & yes \\
    promote, unpivot & yes & yes & yes & yes \\
    aggregate, pivotAttr & no & yes & yes & yes \\
    strict fiberMap (e.g.\ distinct) & no & yes & yes & yes \\
    demote & yes & yes & no & no \\
    pivotKey (name in the key) & no & no & no & no \\
    \bottomrule
  \end{tabular}
\end{table}

\section{Equational laws and inverse pairs}
\label{sec:laws}

The classification is about safety.  A second family of results, all stated as equations
between operations under named side conditions, concerns the algebra's structure: these
are the laws a query planner may use as rewrites, and they identify which operation pairs
are true inverses.

To name a per-row function without defining it separately, we use lambda notation:
$\lambda k\,\rho.\,e$ is the function that sends a key $k$ and a row $\rho$ to the
expression $e$.  For instance, $\lambda k\,\rho.\,\{\rho\}$ returns each row unchanged, as
a singleton multiset.

\begin{prop}
\label{prop:monadlaws}
Flat map satisfies the identity and fusion laws of a Kleisli extension:
$\opmap_{\lambda k\,\rho.\,\{\rho\}} = \mathrm{id}$ and
$\opmap_\psi \circ \opmap_\varphi = \opmap_{\psi^\dagger \circ \varphi}$, where
$(\psi^\dagger \circ \varphi)(k, \rho) = \biguplus_{\rho' \in \varphi(k, \rho)} \psi(k, \rho')$;
and $\opmap_\varphi(\zero) = \zero$.
\end{prop}

\begin{proof}
Fix a table $T$ and a key $k$.  For the identity law,
$\biguplus_{\rho \in T(k)} \{\rho\} = T(k)$.  For the empty table, a union indexed by the
empty multiset is empty.  For fusion, unfolding Definition~\ref{def:map} twice gives
\[
  (\opmap_\psi(\opmap_\varphi T))(k)
  = \biguplus_{\rho' \in \biguplus_{\rho \in T(k)} \varphi(k, \rho)} \psi(k, \rho')
  = \biguplus_{\rho \in T(k)} \; \biguplus_{\rho' \in \varphi(k, \rho)} \psi(k, \rho'),
\]
where the second step is Lemma~\ref{lem:mapadd} applied repeatedly to the union over
$\rho \in T(k)$.  The inner union is $(\psi^\dagger \circ \varphi)(k, \rho)$, so the
right-hand side is $(\opmap_{\psi^\dagger \circ \varphi} T)(k)$.
\end{proof}

The fusion law subsumes the usual filter/filter, filter/mutate and select fusion rules.
It also yields the pushdown laws for the joins of Definition~\ref{def:join}.  Fix the
right table $R$, let $J$ stand for either $\opinner$ or $\opleft$, and let $\jmath$ be its
per-row function, so that $J(T, R) = \opmap_\jmath T$: for the inner join
$\jmath(k, \rho) = \biguplus_{r \in R(\mathrm{key}(k))} \{\rho \oplus r\}$, and for the
left join $\jmath(k, \rho) = \mathrm{pad}(\rho, R(\mathrm{key}(k)))$.  For a predicate $p$
on keys and rows, write $\operatorname{filter}_p$ for the flat map whose per-row function
returns $\{\rho\}$ if $p(k, \rho)$ holds and $\emptyset$ otherwise.

\begin{prop}[Join and filter pushdown]
\label{prop:pushdown}
Let $J$ be either join, with per-row function $\jmath$.
\begin{enumerate}
  \item A join absorbs a preceding flat map: for any $\varphi$,
    $J(\opmap_\varphi T, R) = \opmap_{\jmath^\dagger \circ \varphi}\, T$.
  \item A join commutes with a filter that reads only left columns: for a predicate $p$
    on keys and left rows, let $\hat{p}(k, \rho') = p(k, \rho'{\restriction}_H)$ be the
    predicate on joined rows that applies $p$ to the left columns.  Then
    $\operatorname{filter}_{\hat{p}}(J(T, R)) = J(\operatorname{filter}_p T, R)$.
\end{enumerate}
\end{prop}

\begin{proof}
The first item is the fusion law of Proposition~\ref{prop:monadlaws}, since
$J(\,\cdot\,, R) = \opmap_\jmath$.  For the second, the fusion law turns both sides into
flat maps over $T$, so it suffices to compare their per-row functions at a key $k$ and a
left row $\rho$.  Every row of $\jmath(k, \rho)$ is $\rho \oplus r$ or
$\rho \oplus \miss_G$, and its restriction to $H$ is $\rho$; hence $\hat{p}$ holds on all
of these rows when $p(k, \rho)$ holds, and on none otherwise.  If $p(k, \rho)$ holds, the
left side keeps $\jmath(k, \rho)$ unchanged, and the right side keeps $\rho$ and then
produces $\jmath(k, \rho)$.  If it does not, the left side drops every row of
$\jmath(k, \rho)$, and the right side drops $\rho$ before the join, so both give
$\emptyset$.
\end{proof}

\begin{thm}
\label{thm:keymoves}
If the promoted column is total on $T$ (no row holds $\miss$ there), then the first
equation below holds; the second holds unconditionally:
\[
  \opdemote(\oppromote\,T) = T,
  \qquad
  \oppromote(\opdemote\,T) = T .
\]
Moreover, promote preserves functionality.
\end{thm}

\begin{proof}
Fix $k$.  For the first equation, promote places each row $\rho$ of $T(k)$ at the key
$(k, \rho(h))$ without its column $h$, and demote merges these keys back into $k$,
restoring $\rho(h)$ as the tag.  When the column is total every row has some
$\rho(h) \in D$, so the bags at $(k, d)$, $d \in D$, partition $T(k)$ and the merge
returns $T(k)$; a row with $\rho(h) = \miss$ would be dropped by promote and lost.  For
the second, demote tags every row of $T(k, d)$ with $d$, so the tag column is total by
construction, and promote at $(k, d)$ keeps exactly the rows tagged $d$, which are those
of $T(k, d)$.  For the last claim, the bag of $\oppromote\,T$ at $(k, d)$ is a sub-bag of
$T(k)$ with the column $h$ removed, so it is never larger.
\end{proof}

The key moves are thus a true inverse pair on exactly the domain one would expect.  The
same holds for the reshape pair, with drop semantics and under the hygiene predicates.

\begin{thm}
\label{thm:reshape}
If the wide table $T$ is functional and minimal, then $\oppivot(\opunpivot\,T) = T$.  If
the long table $L$ is functional and minimal, then $\opunpivot(\oppivot\,L) = L$.
\end{thm}

\begin{proof}
Fix $k$.  For the first, functionality leaves two cases.  If $T(k) = \emptyset$, unpivot
emits nothing at any $(k, n)$ and pivot returns $\emptyset$.  If $T(k) = \{\rho\}$,
minimality gives $\rho$ a present cell, so at least one long row is emitted and pivot
rebuilds one wide row; it equals $\rho$ cell by cell, since a present cell is emitted and
read back, and a missing cell emits nothing and reads back as $\miss$.  For the second,
if every $L(k, n)$ is empty, pivot returns $\emptyset$ and unpivot emits nothing.
Otherwise pivot builds one wide row whose cell at $n$ is $\miss$ when $L(k, n) =
\emptyset$, so nothing is emitted there, and is the value of the single row of $L(k, n)$
otherwise.  Minimality makes that value present, so unpivot emits it again, and a row
over the single column $\ast$ is determined by its value.
\end{proof}

No completeness or saturation hypothesis appears.  Minimality is load-bearing in the first
direction, since an all-missing wide row would emit no long rows and its key would vanish.
The keep-missing variant satisfies the first direction on functional tables but cannot satisfy
the second, because it fabricates rows for keys that were absent.  Drop semantics is therefore the right choice: value-missing in the wide
form and row-absent in the long form carry the same information.

\begin{prop}
\label{prop:rectangle}
Call a long table \emph{exhaustive} when a residual key present for one name is
present for all names in $N$.  If the wide table $T$ is total, then $\opunpivot\,T$ is
exhaustive; if the long table $L$ is exhaustive and minimal, then $\oppivot\,L$ is total.
\end{prop}

\begin{proof}
For the first claim, suppose $(k, n_0)$ is present in $\opunpivot\,T$.  A long row at
$(k, n_0)$ is emitted by some row $\rho \in T(k)$.  Since $T$ is total, $\rho(n)$ is known
for every $n \in N$, so $\rho$ emits a long row at every $(k, n)$, and each of these keys
is present.  For the second, let $\rho$ be a row of $(\oppivot\,L)(k)$.  Pivot returns a
row at $k$ only when some $L(k, n')$ is nonempty, and then exhaustiveness makes $L(k, n)$
nonempty for every $n$.  So $\rho(n)$ is the value at $\ast$ of a row of $L(k, n)$; that
row has $\ast$ as its only column, so minimality makes the value known.  Hence no cell of
$\rho$ is missing.
\end{proof}

Totality turns ``this entity appears'' into ``this entity appears at every name'', and
exhaustiveness supplies the row at every $(k, n)$ while minimality supplies the value in
it.  Exhaustiveness propagates through non-dropping flat maps, aggregation and union, and
is destroyed by split, the honest price of keeping the name in the key.

\section{Completeness}
\label{sec:completeness}

We now address the question: in what sense is this set of operations \emph{complete},
that is, able to express all the useful changes one makes to a table?

\subsection{What completeness should mean}

The naive reading, ``$f$ ranges over all functions $\Tab \to \Tab$'', is not a theorem one
can state: that function space is uncountable and full of non-computable functions, and a
data-handling layer powerful enough to compute anything would lose the totality and
optimizability that make it useful.  Completeness must be stated \emph{relative to a
reference model}, exactly as relational completeness is stated relative to the relational
calculus.

The right reference model for our data, a key-indexed family of bags of rows, is the
bag-valued nested relational calculus with an aggregation fold (bag-NRC with $\Sigma$)
\cite{Buneman1995,LibkinWong1997}.  It is generated by a small fixed signature.
Table~\ref{tab:bagnrc} shows that each generator is one of our operations or a short
combination of them.

\begin{table}
  \centering
  \caption{Generators of bag-NRC with $\Sigma$ and the operations that express them.}
  \label{tab:bagnrc}
  \begin{tabular}{ll}
    \toprule
    bag-NRC $+\,\Sigma$ generator & operation \\
    \midrule
    empty, singleton, union $\bnd$ & $\zero$, one-row table, $\opunion$ \\
    functorial map, tuple, projection & $\opmap$ \\
    flatten (one nesting level) & $\oppromote$ \\
    nest / group-by & $\opdemote$ \\
    equality, conditional, filter & $\opmap$ with a predicate body \\
    additive fold $\Sigma$ & $\opagg$ \\
    product / join & $\opleft$, $\opinner$ \\
    \bottomrule
  \end{tabular}
\end{table}

This correspondence is informal: it fixes the reference model, it is not a theorem, and it
is not part of the mechanization.  It also holds only within three restrictions of our
setting.  A table has nesting depth one, a key-indexed bag of flat rows, whereas the
calculus nests to any depth; promote and demote move only components with finite domains;
and our unary joins take a fixed right table, so the product of a table with itself,
which reads the same input twice, is outside them (joins of two split tables are the
subject of Section~\ref{sec:binary}).  Within these restrictions, by Wong's
conservative-extension theorem \cite{Wong1996}, at flat input and output the calculus has
exactly the power of bag relational algebra with grouping and aggregation, the expressive
core of SQL.  Two further verbs test the coverage: \emph{anti-join}
(set difference) is a left join against a fixed table followed by a filter on the
unmatched side, and \emph{duplicate elimination} is a per-key deduplication.  The second
is neither a flat map nor an aggregate, and the natural route to it through those two
passes through promote and demote, hence through finite domains and an unsafe step; it
also loses rows, since promote drops those with a missing cell in the promoted columns.  It is
instead a direct instance of the general per-key form, the strict fiber map of
Section~\ref{sec:fiber}, which is why we count that form as part of the algebra.  We
verify that both verbs, together with filtering and mutation, are split safe.

This gives the first, informal, ``expressive'' sense of completeness.  We now prove a second,
sharper sense tied to safety.

\subsection{Fiber maps and the characterization theorem}
\label{sec:fiber}

The operations $\opmap$ and $\opagg$ share a shape: the output at a key depends only on
the \emph{input bag at that same key}.  We name this shape.

\begin{defi}[Fiber map, strictness, key-locality]
\label{def:fiber}
Let $\Phi$ assign to each key $k$ and multiset $m$ of input rows a multiset $\Phi(k, m)$
of output rows.  The \emph{fiber map} of $\Phi$ is
\[
  (\opfib_\Phi T)(k) = \Phi(k, T(k)).
\]
We call $\Phi$ \emph{strict} if $\Phi(k, \emptyset) = \emptyset$ for all $k$.  An
operation $f$ is \emph{key-local} if $(fT)(k)$ depends only on $T(k)$: whenever
$T(k) = T'(k)$ we have $(fT)(k) = (fT')(k)$.
\end{defi}

Both basic operations are strict fiber maps: $\opmap$ is the fiber map of
$\Phi(k, m) = \biguplus_{\rho \in m} \varphi(k, \rho)$, and $\opagg$ is the fiber map of
$\Phi(k, m) = \{g(k, m)\}$ if $m \neq \emptyset$ else $\emptyset$.  Both $\Phi$'s are
strict.  So is $\oppivotA$ (Definition~\ref{def:pivotattr}): its $\Phi$ sends a nonempty
bag to the single wide row built from it, and the empty bag to $\emptyset$.  The next
proposition therefore gives a second proof of its split safety
(Proposition~\ref{prop:pivotattr}).

\begin{prop}
\label{prop:fib-safe}
If $\Phi$ is strict, then $\opfib_\Phi$ is split safe and key-local.
\end{prop}

\begin{proof}
Key-locality is immediate, since $(\opfib_\Phi T)(k) = \Phi(k, T(k))$ reads only $T(k)$.
For split invariance, let $T_0, T_1$ be disjoint and fix $k$; by disjointness one summand
is empty, say $T_1(k) = \emptyset$.  Then
\[
  (\opfib_\Phi(T_0 \bnd T_1))(k) = \Phi(k, T_0(k) \bnd \emptyset) = \Phi(k, T_0(k)),
\]
while
\[
  (\opfib_\Phi T_0 \bnd \opfib_\Phi T_1)(k)
  = \Phi(k, T_0(k)) \bnd \Phi(k, \emptyset)
  = \Phi(k, T_0(k)) \bnd \emptyset
  = \Phi(k, T_0(k)),
\]
using strictness in the middle.  The two agree.  For disjointness preservation, if
$T_1(k) = \emptyset$ then $(\opfib_\Phi T_1)(k) = \Phi(k, \emptyset) = \emptyset$ by
strictness, so at every key one of the outputs is empty.
\end{proof}

The converse is the heart of the paper.  We need one lemma.

\begin{lem}
\label{lem:empty}
If $f$ is split invariant, then $f(\zero) = \zero$.
\end{lem}

\begin{proof}
The empty table is disjoint from itself and $\zero \bnd \zero = \zero$.  Split invariance
gives
\[
  f(\zero) = f(\zero \bnd \zero) = f(\zero) \bnd f(\zero).
\]
Fix an output key $k$ and write $x = f(\zero)(k)$.  Then $x = x \bnd x$, so taking
cardinalities $|x| = |x| + |x| = 2|x|$, whence $|x| = 0$ and $x = \emptyset$.  As $k$
was arbitrary, $f(\zero) = \zero$.
\end{proof}

\begin{thm}[Safe completeness]
\label{thm:safe}
Let $f$ be a key-preserving operation, $f : \Tab(K, H, \sigma) \to \Tab(K, H', \sigma')$.
Then $f$ is split invariant and key-local if and only if $f = \opfib_\Phi$ for some strict
$\Phi$.
\end{thm}

\begin{proof}
$(\Leftarrow)$ This is Proposition~\ref{prop:fib-safe}: a strict fiber map is split
invariant and key-local.

$(\Rightarrow)$ Suppose $f$ is split invariant and key-local.  For a key $k$ and a
multiset $m$ of rows, let $\delta_k^m$ be the \emph{point table} with $\delta_k^m(k) = m$
and $\delta_k^m(k') = \emptyset$ for $k' \neq k$, and define
\[
  \Phi(k, m) \;=\; f(\delta_k^m)(k).
\]
We claim $f = \opfib_\Phi$.  Fix a table $T$ and a key $k$.  The point table
$\delta_k^{T(k)}$ agrees with $T$ at key $k$, both having value $T(k)$ there.
Key-locality therefore gives
\[
  (fT)(k) = f\bigl(\delta_k^{T(k)}\bigr)(k) = \Phi\bigl(k, T(k)\bigr)
  = (\opfib_\Phi T)(k).
\]
Since $T$ and $k$ were arbitrary, $f = \opfib_\Phi$.

It remains to check that $\Phi$ is strict.  The point table $\delta_k^{\emptyset}$ is the
empty table $\zero$, so
\[
  \Phi(k, \emptyset) = f\bigl(\delta_k^{\emptyset}\bigr)(k) = f(\zero)(k) = \emptyset
\]
by Lemma~\ref{lem:empty}.  Hence $\Phi$ is strict, completing the proof.
\end{proof}

Since a strict fiber map is split safe (Proposition~\ref{prop:fib-safe}), the theorem
reads equally with ``split safe'' in place of ``split invariant'': for key-local,
key-preserving operations the two notions coincide.

\begin{rem}[What each hypothesis contributes]
\label{rem:hypotheses}
The two hypotheses of Theorem~\ref{thm:safe} do unequal work, and the proof shows it.
Key-locality alone gives the representation $f = \opfib_\Phi$; split invariance is used
only through Lemma~\ref{lem:empty}, to make $\Phi$ strict.  For a key-local,
key-preserving operation $f$, the following are therefore equivalent: $f$ is split
invariant; $f$ is split safe; $f(\zero) = \zero$.  The content of the theorem is thus
not the difficulty of its proof but the identification of the two conditions: per-key
dependence is what makes an operation a fiber map, and among fiber maps the only way to
fail against a split is to create rows at a key that holds none.
\end{rem}

Read in plain words, Theorem~\ref{thm:safe} says: the key-preserving, key-local
operations that are safe against splits are \emph{precisely} those that act on each
group independently and send an empty group to an empty group.  The fiber map is the
general form of such an operation; $\opmap$ (act on each row) and $\opagg$ (fold each
group) are its two named instances, not its generators.  Duplicate elimination and the
per-group step of a window function (Remark~\ref{rem:window}) are strict fiber maps that
are neither.  For a language whose type system admits only safe operations, this means
that a single per-key primitive suffices and the admitted catalog is complete rather
than ad hoc: any further split-invariant, key-local operation a user might ask for is
already a fiber map.

\subsection{Both hypotheses are necessary}
\label{sec:necessity}

The characterization is sharp: neither strictness nor key-locality can be dropped.

\begin{prop}
\label{prop:nonstrict}
There is a non-strict fiber map that is not split invariant.
\end{prop}

\begin{proof}
Let $\Phi(k, m) = \{\rho_0\}$ be constant, ignoring $m$; this is not strict, since
$\Phi(k, \emptyset) = \{\rho_0\} \neq \emptyset$.  Then $\opfib_\Phi(\zero)$ is the table
with one row $\rho_0$ at each key, which is not $\zero$, contradicting
Lemma~\ref{lem:empty}.  Hence $\opfib_\Phi$ is not split invariant.
\end{proof}

\begin{prop}
\label{prop:keyswap}
There is a split-invariant operation that is not key-local, hence not a fiber map.
\end{prop}

\begin{proof}
Let $K = \{0, 1\}$ and define $\mathrm{swap}(T)(b) = T(1 - b)$, exchanging the two keys.
It is even a union homomorphism:
\[
  \mathrm{swap}(T_0 \bnd T_1)(b) = (T_0 \bnd T_1)(1 - b) = T_0(1 - b) \bnd T_1(1 - b)
  = \mathrm{swap}(T_0)(b) \bnd \mathrm{swap}(T_1)(b).
\]
But it is not key-local: its value at key $b$ reads the input at key $1 - b$, so two
tables agreeing at $b$ but differing at $1 - b$ are sent to different outputs at $b$.  A
non-key-local operation is no fiber map, so key-locality cannot be dropped from
Theorem~\ref{thm:safe}.
\end{proof}

The example also marks the limit of what split safety guarantees.  The operation
$\mathrm{swap}$ preserves disjointness as well, since it only relabels keys, so it is
split safe.  No information crosses the split: $\mathrm{swap}(T_0)$ is computed from
$T_0$ alone.  But the rows of $T_0$ now sit at the keys of $T_1$.  Split safety says that
the outputs $f(T_0)$ and $f(T_1)$ are a split of $f(T_0 \bnd T_1)$; it does not say that
they are the split of the output by the original assignment of keys to parts.  A pipeline
that splits again by key after a step that is not key-local must therefore track where
the keys went, and key-locality is the hypothesis under which there is nothing to track.
The same consideration applies to the locality hypotheses of Theorems~\ref{thm:reindex}
and~\ref{thm:binary}, which fix in advance where each output key reads its input.

\subsection{Key-changing operations}

The reshaping operation $\opunpivot$ and the key move $\oppromote$ change the key but
still read each output key from a \emph{single} input key, related by a function $r$ from
output keys to input keys.  The whole characterization lifts to them.

\begin{defi}[Reindex map]
\label{def:reindex}
For $r : K' \to K$ and $\Phi$ as before, the \emph{reindex map} along $r$ is
\[
  (\opre_{r, \Phi} T)(k') = \Phi\bigl(k', T(r(k'))\bigr).
\]
An operation $f$ is \emph{$r$-local} if $(fT)(k')$ depends only on $T(r(k'))$.
\end{defi}

A fiber map is the case $r = \mathrm{id}$.  Both $\opunpivot$ and $\oppromote$ are
reindex maps along the projection $r(k, v) = k$.

\begin{thm}
\label{thm:reindex}
Fix $r : K' \to K$.  An operation $f : \Tab(K, H, \sigma) \to \Tab(K', H', \sigma')$ is
split invariant and $r$-local if and only if $f = \opre_{r, \Phi}$ for some strict $\Phi$.
\end{thm}

\begin{proof}
The proof is the same as for Theorem~\ref{thm:safe}, reading the single relevant input key
$r(k')$ wherever the fiber version read $k'$.  For $(\Leftarrow)$, in the split-invariance
step disjointness at the key $r(k')$ makes one summand empty and strictness absorbs
$\Phi(k', \emptyset) = \emptyset$, exactly as in Proposition~\ref{prop:fib-safe}.  For
$(\Rightarrow)$, define $\Phi(k', m) = f\bigl(\delta_{r(k')}^{m}\bigr)(k')$; $r$-locality
gives $(fT)(k') = f\bigl(\delta_{r(k')}^{T(r(k'))}\bigr)(k') = \Phi(k', T(r(k')))$, and
strictness follows from $f(\zero) = \zero$ (Lemma~\ref{lem:empty}, which is stated for an
arbitrary output key).
\end{proof}

Operation $\opdemote$ is genuinely different: one output key $k$ reads the whole \emph{fiber}
$\{(k, d) : d \in D\}$ of input keys.  We capture that dual shape too.

\begin{defi}[Gather map]
\label{def:gather}
For a combiner $\Psi$ taking a key $k$ and a family $(m_d)_{d \in D}$ of input multisets
to an output multiset,
\[
  (\opgat_\Psi T)(k) = \Psi\bigl(k,\ (T(k, d))_{d \in D}\bigr).
\]
We call $\Psi$ \emph{additive} if it distributes over pointwise union of families:
$\Psi(k, (m_d \bnd m'_d)_d) = \Psi(k, (m_d)_d) \bnd \Psi(k, (m'_d)_d)$.
\end{defi}

\begin{prop}
\label{prop:gather}
If $\Psi$ is additive then $\opgat_\Psi$ is a union homomorphism, hence split invariant.
In particular $\opdemote$ is the gather map whose combiner sums the tagged fibers, and
this combiner is additive.
\end{prop}

\begin{proof}
At each key $k$, $(\opgat_\Psi(T_0 \bnd T_1))(k) = \Psi(k, (T_0(k, d) \bnd T_1(k, d))_d)$,
which by additivity equals $\Psi(k, (T_0(k, d))_d) \bnd \Psi(k, (T_1(k, d))_d) =
(\opgat_\Psi T_0 \bnd \opgat_\Psi T_1)(k)$.  The summing combiner of $\opdemote$ is
additive because tagging and finite sums distribute over $\bnd$, as in
Proposition~\ref{prop:proj-bh}.
\end{proof}

The gather shape is exactly the one that loses disjointness preservation: distinct input
keys $(k, d)$ collapse onto one output key $k$, so two tables a split separated by $d$ can
both land at $k$ (Proposition~\ref{prop:proj-notpd}).  Figure~\ref{fig:shapes} contrasts
the three shapes.  This draws the final boundary:

\begin{figure}
  \centering
  \begin{tikzpicture}[
      every node/.style={font=\footnotesize},
      key/.style={draw, rounded corners, inner sep=2pt, minimum width=11mm,
        minimum height=5mm},
      zero/.style={key, fill=gray!35},
      one/.style={key},
      mixed/.style={key, path picture={\fill[gray!35, sharp corners]
        (path picture bounding box.south west) rectangle (path picture bounding box.north);}},
      line/.style={draw, -latex}]
    \begin{scope}
      \node at (0, 0.75) {input};
      \node at (2.6, 0.75) {output};
      \node[zero] (a1) at (0, 0) {$k_1$};
      \node[one] (a2) at (0, -1.2) {$k_2$};
      \node[one] (a3) at (0, -2.4) {$k_3$};
      \node[zero] (b1) at (2.6, 0) {$k_1$};
      \node[one] (b2) at (2.6, -1.2) {$k_2$};
      \node[one] (b3) at (2.6, -2.4) {$k_3$};
      \path[line] (a1) -- (b1);
      \path[line] (a2) -- (b2);
      \path[line] (a3) -- (b3);
      \node[align=center] at (1.3, -3.5) {(a) fiber map \\ $\opmap$, $\opagg$, $\oppivotA$};
    \end{scope}
    \begin{scope}[xshift=5cm]
      \node at (0, 0.75) {input};
      \node at (2.6, 0.75) {output};
      \node[zero] (c1) at (0, -0.4) {$k_1$};
      \node[one] (c2) at (0, -2.0) {$k_2$};
      \node[zero] (d1) at (2.6, 0) {$(k_1, a)$};
      \node[zero] (d2) at (2.6, -0.8) {$(k_1, b)$};
      \node[one] (d3) at (2.6, -1.6) {$(k_2, a)$};
      \node[one] (d4) at (2.6, -2.4) {$(k_2, b)$};
      \path[line] (c1.east) -- (d1.west);
      \path[line] (c1.east) -- (d2.west);
      \path[line] (c2.east) -- (d3.west);
      \path[line] (c2.east) -- (d4.west);
      \node[align=center] at (1.3, -3.5) {(b) reindex map \\ $\opunpivot$, $\oppromote$};
    \end{scope}
    \begin{scope}[xshift=10cm]
      \node at (0, 0.75) {input};
      \node at (2.6, 0.75) {output};
      \node[zero] (e1) at (0, 0) {$(k_1, a)$};
      \node[one] (e2) at (0, -0.8) {$(k_1, b)$};
      \node[one] (e3) at (0, -1.6) {$(k_2, a)$};
      \node[one] (e4) at (0, -2.4) {$(k_2, b)$};
      \node[mixed] (f1) at (2.6, -0.4) {$k_1$};
      \node[one] (f2) at (2.6, -2.0) {$k_2$};
      \path[line] (e1.east) -- (f1.west);
      \path[line] (e2.east) -- (f1.west);
      \path[line] (e3.east) -- (f2.west);
      \path[line] (e4.east) -- (f2.west);
      \node[align=center] at (1.3, -3.5) {(c) gather map \\ $\opdemote$};
    \end{scope}
  \end{tikzpicture}
  \caption{The three shapes, by the input keys that an output key reads.  An arrow from
    an input key to an output key means that the output bag is computed from that input
    bag.  The shading shows a split of the input, one half gray and the other white, and
    the output keys at which the image of each half can be present.  In (a) and (b) every
    output key reads a single input key, so the two images stay disjoint.  In (c) the
    output key $k_1$ receives rows from both halves, which is the failure of
    disjointness preservation.}
  \label{fig:shapes}
\end{figure}
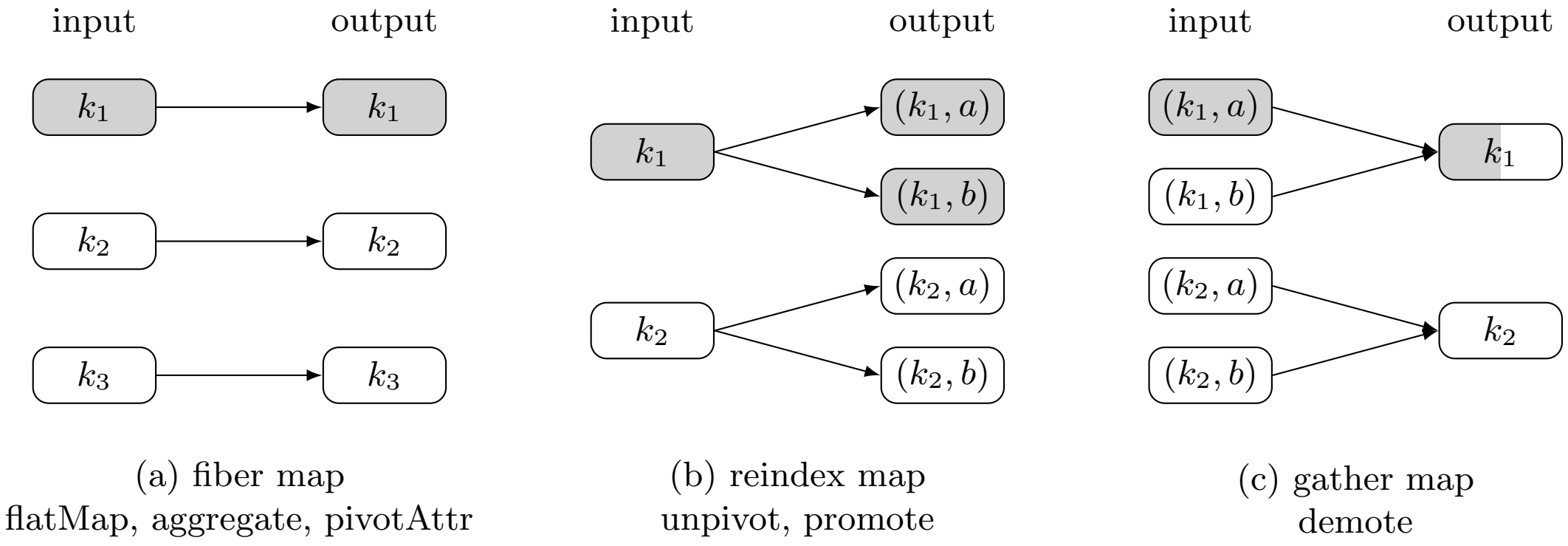

\begin{center}
\begin{tabular}{p{4.2cm}p{4.4cm}p{3.8cm}}
  \toprule
  shape & reads & status \\
  \midrule
  reindex map (including fiber map) & one input key per output key & split safe \\
  gather map ($\opdemote$) & a fiber of input keys per output key & split invariant, not split safe \\
  \bottomrule
\end{tabular}
\end{center}

Every operation of the algebra is therefore placed: the safe operations are the strict
reindex maps (with the key-preserving $\opmap$ and $\opagg$ as the central case), and the
one operation that merges keys, $\opdemote$, is split invariant but not safe to pipeline,
precisely the operation the data scientist must use with care.

\subsection{Binary joins}
\label{sec:binary}

So far the right table of a join was a fixed parameter.  We now let both tables be
split, for the two joins of Definition~\ref{def:join} seen as binary operations.  (The
right and full outer joins also emit unmatched right rows, which have no key of $K$ to
live at when $\mathrm{key}$ is not invertible; we do not treat them.)

\paragraph{The four-term statement.}
The natural two-argument version of split invariance asks, for an operation $f$ and
disjoint $T_0, T_1$ and disjoint $R_0, R_1$, that
\begin{equation}\tag{4T}\label{eq:fourterm}
  f(T_0 \bnd T_1,\, R_0 \bnd R_1) = \biguplus_{i, j \in \{0,1\}} f(T_i, R_j).
\end{equation}
Call $f$ a \emph{bihomomorphism} if \eqref{eq:fourterm} holds without the disjointness
hypotheses.

\begin{prop}
\label{prop:inner-bihom}
$\opinner$ is a bihomomorphism, and it is a union homomorphism in each argument.
\end{prop}

\begin{proof}
Fix $k$ and $u = \mathrm{key}(k)$.  Distributing the multiset bind over $\bnd$ in each
of the two indices (as in Proposition~\ref{prop:map}),
$\opinner(T_0 \bnd T_1, R_0 \bnd R_1)(k) =
\biguplus_{\rho \in T_0(k) \bnd T_1(k)} \biguplus_{r \in R_0(u) \bnd R_1(u)}
\{\rho \oplus r\} = \biguplus_{i, j} \opinner(T_i, R_j)(k)$.
\end{proof}

Dropping an unmatched row means contributing the empty multiset, the unit of $\bnd$;
the per-key cross product is a bilinear map of the commutative monoid $(\bags, \bnd,
\emptyset)$, and bilinear maps distribute over unions in both arguments at once.  So the
intuition that the inner join is the dangerous one, because it erases rows, points at the
wrong operation.

\begin{prop}
\label{prop:left-fails}
$\opleft$ is a union homomorphism in its left argument, but it is not split invariant in
its right argument, and it does not satisfy \eqref{eq:fourterm}.
\end{prop}

\begin{proof}
For fixed $R$, $T \mapsto \opleft(T, R)$ is the flat map of
Definition~\ref{def:join}, so Proposition~\ref{prop:map} applies.  For the right
argument take $K = U = \{\ast\}$, $\mathrm{key} = \mathrm{id}$, $T(\ast) = \{\rho\}$,
$R_0(\ast) = \{r\}$ and $R_1 = \zero$, which are disjoint.  Then $\opleft(T, R_0 \bnd
R_1)(\ast) = \{\rho \oplus r\}$ has one row, while $(\opleft(T, R_0) \bnd
\opleft(T, R_1))(\ast) = \{\rho \oplus r\} \bnd \{\rho \oplus \miss_G\}$ has two.
Instantiating \eqref{eq:fourterm} at $T_0 = T$, $T_1 = \zero$ gives the same equation, so
it fails as well.
\end{proof}

The non-linearity is the padding: $\mathrm{pad}(\rho, -)$ is a case split on the
emptiness of the right fiber, and emptiness is not additive.  Whether a left row receives
a value or a missing marker depends on which half of the reference its match landed in.

\paragraph{Aligned splits and the diagonal law.}
\eqref{eq:fourterm} is nevertheless not the leakage-freedom property: its right-hand side
contains the cross terms $f(T_0, R_1)$, training rows joined against test-side reference
rows, which are what leakage is.  The statement that mirrors the semantics of a split
(Section~\ref{sec:semantics}) routes each entity, with its rows in \emph{every} table, to
one side.

\begin{defi}[Aligned split, diagonal law]
\label{def:aligned}
Indicators $s : K \to \{0, 1\}$ and $s_R : U \to \{0, 1\}$ are \emph{aligned} if
$s = s_R \circ \mathrm{key}$.  A binary operation $f$ satisfies the \emph{aligned
diagonal law} if for all aligned $s, s_R$, with $(T_0, T_1) = \opsplit_s(T)$ and
$(R_0, R_1) = \opsplit_{s_R}(R)$,
\[
  f(T, R) = f(T_0, R_0) \bnd f(T_1, R_1).
\]
\end{defi}

\begin{defi}[Binary fiber map]
\label{def:bifiber}
For $\Phi$ taking a key and two multisets to a multiset,
$\opbifib_\Phi(T, R)(k) = \Phi\bigl(k, T(k), R(\mathrm{key}(k))\bigr)$.  An operation $f$
is \emph{bi-key-local} if $f(T, R)(k)$ depends only on $T(k)$ and $R(\mathrm{key}(k))$,
and $\Phi$ is \emph{jointly strict} if $\Phi(k, \emptyset, \emptyset) = \emptyset$.
\end{defi}

Both joins are binary fiber maps, with $\Phi(k, m, n) = \biguplus_{\rho \in m}
\mathrm{pad}(\rho, n)$ for $\opleft$ and the same without padding for $\opinner$, and
both are jointly strict.

\begin{lem}
\label{lem:empty2}
If $f$ satisfies the aligned diagonal law, then $f(\zero, \zero) = \zero$.
\end{lem}

\begin{proof}
Splitting $(\zero, \zero)$ by constant indicators gives $f(\zero,\zero) = f(\zero,\zero)
\bnd f(\zero,\zero)$, and a cardinality count at each key, as in Lemma~\ref{lem:empty},
forces $f(\zero, \zero)(k) = \emptyset$.
\end{proof}

\begin{thm}[Binary safe completeness]
\label{thm:binary}
A binary operation $f : \Tab(K, H, \sigma) \times \Tab(U, G, \tau) \to \Tab(K, H',
\sigma')$ is bi-key-local and satisfies the aligned diagonal law if and only if
$f = \opbifib_\Phi$ for some jointly strict $\Phi$.  Moreover, under alignment the two
halves $f(T_0, R_0)$ and $f(T_1, R_1)$ are disjoint.
\end{thm}

\begin{proof}
$(\Leftarrow)$ Bi-key-locality is immediate.  Fix $k$, $i = s(k)$ and $u = \mathrm{key}(k)$.
Alignment gives $s_R(u) = i$, so $T_{1-i}(k) = \emptyset = R_{1-i}(u)$.  The opposite-half
term is $\Phi(k, \emptyset, \emptyset) = \emptyset$ by joint strictness, and the $i$-term
is $\Phi(k, T_i(k), R_i(u)) = \Phi(k, T(k), R(u)) = f(T, R)(k)$.  The same computation
shows that at $k$ one of the two halves is empty.

$(\Rightarrow)$ With point tables $\delta_k^m$ as in Theorem~\ref{thm:safe}, put
$\Phi(k, m, n) = f(\delta_k^m, \delta_{\mathrm{key}(k)}^n)(k)$.  The pair
$(\delta_k^{T(k)}, \delta_{\mathrm{key}(k)}^{R(\mathrm{key}(k))})$ agrees with $(T, R)$
at $(k, \mathrm{key}(k))$, so bi-key-locality gives $f(T,R)(k) = \Phi(k, T(k),
R(\mathrm{key}(k)))$.  Joint strictness is Lemma~\ref{lem:empty2}.
\end{proof}

\begin{prop}
\label{prop:aligned}
$\opinner$ and $\opleft$ satisfy the aligned diagonal law.  Alignment is necessary: for
unaligned indicators both laws fail.
\end{prop}

\begin{proof}
Sufficiency is Theorem~\ref{thm:binary}, both joins being jointly strict binary fiber
maps.  For necessity take $K = U = \{\ast\}$, $T = \{\rho\}$, $R = \{r\}$, $s \equiv 0$
and $s_R \equiv 1$, so the entity sits on side $0$ and its reference row on side $1$.
Then $\opinner(T, R)(\ast) = \{\rho \oplus r\}$ but the diagonal right-hand side is
$\opinner(T, \zero) \bnd \opinner(\zero, R) = \zero$, and $\opleft(T, R)(\ast) =
\{\rho \oplus r\}$ while the diagonal right-hand side is $\{\rho \oplus \miss_G\}$.
\end{proof}

Theorem~\ref{thm:binary} requires joint strictness $\Phi(k, \emptyset, \emptyset) =
\emptyset$ but not left strictness $\Phi(k, \emptyset, n) = \emptyset$: alignment makes
the latter unreachable except at $n = \emptyset$.  The classification is as follows.

\begin{center}
\begin{tabular}{lccccc}
  \toprule
  operation & bihom. & \eqref{eq:fourterm} & left arg. & right arg. & aligned diag. \\
  \midrule
  $\opinner$ & yes & yes & hom. & hom. & yes \\
  $\opleft$ & no & no & hom. & not split inv. & yes \\
  \bottomrule
\end{tabular}
\end{center}

This relocates the danger of a binary join: it is not in the join operator but in the
provenance of the split.  Joins are safe when the reference table is split by the same
entity indicator through $\mathrm{key}$ (Proposition~\ref{prop:aligned}) and fail when it
is not.  The classic leak, joining back statistics computed from the whole table, is the
composite $T \mapsto \opinner(T, g(T))$, where $R = g(T)$ depends on all of $T$ and so
is not aligned with a split of $T$; its split variance is inherited from that dependence,
not from the join.  This parallels how the pivot and window risks were relocated onto
$\opdemote$.  For the mean, the opening example, the failure is a theorem.

\begin{prop}
\label{prop:leak}
Let $T$ have one numeric column, let $\mathrm{key}$ be constant, and let $g(T)$ be the
one-row reference table holding the mean of the present values of $T$.  The composite
$T \mapsto \opinner(T, g(T))$ is not split invariant, and neither is mean imputation,
the composite followed by the flat map that keeps a present value and replaces a missing
one by the joined mean.
\end{prop}

\begin{proof}
Take the table and split of Figure~\ref{fig:impute}.  On the whole table every row joins
the mean $40$; on the half holding ids $1$ and $2$ the rows join $20$.  So the joined
column already differs at id~$1$, and after the fill the imputed age at id~$2$ is $40$ on
the left of the split-invariance equation and $20$ on the right.
\end{proof}

\section{Mechanization}
\label{sec:mech}

Every lemma, proposition and theorem of this paper is formally verified in Lean~4
\cite{Moura2021} (version \texttt{v4.31.0}) with Mathlib \cite{Mathlib2020} (tag
\texttt{v4.31.0}).  A table is represented literally as Definition~\ref{def:table}:
\begin{gather*}
  \text{\lean{Table K H $\sigma$}} \;:=\; \{\, \text{\lean{rows}} : K \to \text{\lean{Multiset (Row H $\sigma$)}} \,\}, \\
  \text{\lean{Row H $\sigma$}} \;:=\; (h : H) \to \text{\lean{Option ($\sigma$ h)}},
\end{gather*}
with Mathlib's \lean{Multiset} supplying the quotient of lists by permutation, its
\lean{bind} supplying the Kleisli extension behind $\opmap$, and \lean{Finset} sums
supplying the gather of $\opdemote$.  The three safety properties, split safety, and
key-locality are predicates on functions between such tables, so each row of
Table~\ref{tab:classification} is a theorem about an operation and the completeness
theorems are statements about all functions of a given type.

The development that backs this paper comprises the core definitions and operations, the
split-safety classification, the equational laws, the reshape results, the rectangle
facts, and the completeness results (fiber maps, reindex maps, derived verbs, the
attribute pivot, binary joins), and the mean-join leak, about 2,600 lines in thirteen
modules.  It
contains no \lean{sorry}, and a continuous-integration gate fails the build if any
constant depends on an axiom other than \lean{propext}, \lean{Classical.choice} and
\lean{Quot.sound} (choice is used only in the noncomputable definition of pivot's cell
read).  The type checker of a prototype data-handling language consumes the
classification; it is not part of the development.  Table~\ref{tab:lean} maps
each statement of this paper to the declarations that check it.  Lean names follow the
mathematical names of the operations, and a theorem is named by its subject followed by
the property it establishes (for instance \lean{aggregate\_splitSafe}); the only
variant without a counterpart in the text is \lean{unpivotKeepMissing}.

The development is archived with a DOI \cite{VerriFormal2026}.

Several adjectives name conditions on tables and operations, and they are easy to
confuse; Table~\ref{tab:glossary} fixes them.

\begin{table}
  \centering
  \small
  \caption{Glossary of the predicates used in the paper and in the development.}
  \label{tab:glossary}
  \begin{tabular}{@{}l l >{\raggedright\arraybackslash}p{7.2cm}@{}}
    \toprule
    Lean name & about & meaning \\
    \midrule
    \lean{Minimal} & table & every row has at least one known cell \\
    \lean{Total} & table & every cell of every row is known \\
    \lean{Functional} & table & at most one row at each key \\
    \lean{Exhaustive} & long table & a residual key present for one name is present for all names \\
    \lean{Strict} & fiber action & the empty bag goes to the empty bag \\
    \lean{KeyLocal} & operation & the output at $k$ reads the input at $k$ only \\
    \lean{JointlyStrict} & binary fiber action & empty left and right bags go to the empty bag \\
    \lean{BiKeyLocal} & binary operation & the output at $k$ reads $T(k)$ and $R(\mathrm{key}(k))$ only \\
    \lean{Aligned} & pair of indicators & the right indicator is the left one composed with $\mathrm{key}$ \\
    \bottomrule
  \end{tabular}
\end{table}

{\small
  \begin{longtable}{@{}l>{\raggedright\arraybackslash}p{8.6cm}@{}}
    \caption{Statements of this paper and the Lean declarations that check them.}
    \label{tab:lean} \\
    \toprule
    statement & declarations \\
    \midrule
    \endfirsthead
    \multicolumn{2}{@{}l}{\emph{Table~\ref{tab:lean}, continued}} \\
    \toprule
    statement & declarations \\
    \midrule
    \endhead
    \bottomrule
    \endlastfoot
    Proposition~\ref{prop:monoid} & \lean{union\_comm}, \lean{union\_assoc}, \lean{union\_empty} \\
    Proposition~\ref{prop:split} & \lean{split\_disjoint}, \lean{union\_split}, \lean{split\_union} \\
    Proposition~\ref{prop:uniondisj} & \lean{union\_disjoint\_iff} \\
    Lemma~\ref{lem:mapadd} & \lean{Multiset.add\_bind} (Mathlib) \\
    Proposition~\ref{prop:tagged} & \lean{taggedSplit\_taggedUnion\_left}, \lean{taggedSplit\_taggedUnion\_right} \\
    Proposition~\ref{prop:bh-si} & \lean{UnionHom.splitInvariant} \\
    Theorem~\ref{thm:comp} & \lean{SplitSafe.id}, \lean{SplitSafe.comp} \\
    Proposition~\ref{prop:map} & \lean{flatMap\_unionHom}, \lean{flatMap\_splitInvariant}, \lean{flatMap\_preservesDisjoint}, \lean{flatMap\_splitSafe}; for the joins, promote and unpivot: \lean{leftJoin\_splitSafe}, \lean{innerJoin\_splitSafe}, \lean{promote\_splitSafe}, \lean{unpivot\_splitSafe} \\
    Proposition~\ref{prop:agg-si} & \lean{aggregate\_splitInvariant}, \lean{aggregate\_preservesDisjoint}, \lean{aggregate\_splitSafe} \\
    Proposition~\ref{prop:agg-notbh} & \lean{aggregate\_not\_unionHom} \\
    Proposition~\ref{prop:proj-bh} & \lean{demote\_unionHom} \\
    Proposition~\ref{prop:proj-notpd} & \lean{demote\_not\_preservesDisjoint} \\
    Proposition~\ref{prop:pivot} & \lean{pivotKey\_not\_splitInvariant}, \lean{pivotKey\_not\_preservesDisjoint} \\
    Proposition~\ref{prop:pivotattr} & \lean{pivotAttr\_splitSafe}, \lean{pivotAttr\_not\_unionHom}, \lean{pivotAttr\_reversible} \\
    Remark~\ref{rem:minimal} & \lean{Minimal.bind}, \lean{Minimal.split} \\
    Proposition~\ref{prop:monadlaws} & \lean{flatMap\_id}, \lean{flatMap\_flatMap}, \lean{flatMap\_empty} \\
    Proposition~\ref{prop:pushdown} & \lean{leftJoin\_flatMap}, \lean{innerJoin\_flatMap}, \lean{leftJoin\_filter\_pushdown}, \lean{innerJoin\_filter\_pushdown} \\
    Theorem~\ref{thm:keymoves} & \lean{demote\_promote}, \lean{promote\_demote}, \lean{promote\_functional} \\
    Theorem~\ref{thm:reshape} & \lean{pivotKey\_unpivot}, \lean{unpivot\_pivotKey}; keep-missing variant: \lean{pivotKey\_unpivotKeepMissing} \\
    Proposition~\ref{prop:rectangle} & \lean{unpivot\_exhaustive}, \lean{pivotKey\_total\_of\_exhaustive}; propagation: \lean{flatMap\_exhaustive}, \lean{aggregate\_exhaustive}, \lean{union\_exhaustive}, \lean{split\_not\_exhaustive} \\
    derived verbs (Section~\ref{sec:completeness}) & \lean{filterRows\_splitSafe}, \lean{mutateCol\_splitSafe}, \lean{antiJoin\_splitSafe}, \lean{distinct\_splitSafe} \\
    Definition~\ref{def:fiber}, instances & \lean{flatMap\_eq\_fiberMap}, \lean{aggregate\_eq\_fiberMap}, \lean{pivotAttr\_eq\_fiberMap}, \lean{pivotAttr\_strict} \\
    Proposition~\ref{prop:fib-safe} & \lean{fiberMap\_splitSafe}, \lean{fiberMap\_keyLocal} \\
    Lemma~\ref{lem:empty} & \lean{splitInvariant\_empty} \\
    Theorem~\ref{thm:safe} & \lean{splitInvariant\_keyLocal\_iff\_fiberMap} \\
    Remark~\ref{rem:hypotheses} & \lean{keyLocal\_eq\_fiberMap}, \lean{KeyLocal.splitInvariant\_iff\_empty}, \lean{KeyLocal.splitInvariant\_iff\_splitSafe} \\
    Proposition~\ref{prop:nonstrict} & \lean{fiberMap\_nonstrict\_not\_splitInvariant} \\
    Proposition~\ref{prop:keyswap} & \lean{keySwap\_splitInvariant}, \lean{keySwap\_splitSafe}, \lean{keySwap\_not\_keyLocal} \\
    Definition~\ref{def:reindex}, instances & \lean{fiberMap\_eq\_reindexMap}, \lean{unpivotKeepMissing\_eq\_reindexMap}, \lean{promote\_eq\_reindexMap} \\
    Theorem~\ref{thm:reindex} & \lean{splitInvariant\_reindexLocal\_iff\_reindexMap} \\
    Proposition~\ref{prop:gather} & \lean{gatherMap\_unionHom}, \lean{demote\_eq\_gatherMap}, \lean{demote\_additiveGather} \\
    Proposition~\ref{prop:inner-bihom} & \lean{innerJoin\_bihom}, \lean{BiHom.fourTerm}, \lean{innerJoin\_unionHom}, \lean{innerJoin\_unionHom\_right} \\
    Proposition~\ref{prop:left-fails} & \lean{leftJoin\_unionHom}, \lean{leftJoin\_not\_splitInvariant\_right}, \lean{leftJoin\_not\_fourTerm} \\
    Lemma~\ref{lem:empty2} & \lean{AlignedDiagonal.map\_zero} \\
    Theorem~\ref{thm:binary} & \lean{alignedDiagonal\_biKeyLocal\_iff\_biFiberMap}, \lean{biFiberMap\_aligned\_disjoint} \\
    Proposition~\ref{prop:aligned} & \lean{innerJoin\_alignedDiagonal}, \lean{leftJoin\_alignedDiagonal}, \lean{innerJoin\_not\_alignedDiagonal}, \lean{leftJoin\_not\_alignedDiagonal} \\
    Proposition~\ref{prop:leak} & \lean{joinMean\_not\_splitInvariant}, \lean{imputeMean\_not\_splitInvariant} \\
  \end{longtable}
}

\section{Conclusion and open problems}
\label{sec:conclusion}

We have given a compact algebra of operations on indexed tables modeled as key-indexed
bags of rows, and we have made the leakage-relevant property of split invariance
precise.  The multiset model makes union a commutative monoid, which lets the whole
development go through without side conditions on order: each operation is classified as
split invariant, as a union homomorphism, and as split safe, with aggregate and demote
marking the two boundaries, and the reshape and key-move pairs are proved to be true
inverses on cleanly characterized domains.  The central result, Theorem~\ref{thm:safe},
characterizes the safe key-preserving, key-local operations exactly as the strict fiber
maps, and
Theorem~\ref{thm:reindex} extends this to key-changing operations, and
Theorem~\ref{thm:binary} to binary joins under aligned splits.  Together with the
expressive correspondence to bag-NRC with aggregation, this gives a precise, two-sided
sense in which the operations are complete: they express the practical verb set, and
within it the strict fiber maps are \emph{exactly} the key-local transformations that
are safe against splits.

Two problems remain open.

\begin{oprob}[Axis-blind splits]
Split destroys exhaustiveness (Proposition~\ref{prop:rectangle}) because a predicate may
read the name axis.  A split whose predicate ignores that axis should preserve it; the
precise statement and its mechanization are pending.
\end{oprob}

\begin{oprob}[Decomposable aggregates]
Split invariance treats every whole-group aggregate alike (Remark~\ref{rem:holistic}).
Within that class, the aggregates that are folds of a commutative monoid admit a sharper
law, that folding shards and combining equals folding the whole, which licenses
incremental evaluation.  Characterizing the intersection of the two disciplines, the
operations that are both split safe and shard-decomposable, is the natural next step
toward a planner for split-safe pipelines.
\end{oprob}

\subsection*{Limitations}

The results should be read with the following limits in mind.

\paragraph{Sufficient, not necessary.}
Split invariance rules out one failure mode: computing on the whole data before
splitting.  It is a conservative criterion and not a characterization of leakage freedom.
Legitimate preprocessing such as fitting a scaler on the training half and applying it to
the test half is rejected: modeled as a join against a reference computed from the
training half, it is a binary operation whose reference is not aligned with the split
(Proposition~\ref{prop:aligned}), although the step is sound in practice.  Other
kinds of leakage are not addressed at all: temporal leakage, in which the future informs
the past, and target leakage through a feature that encodes the label.  Moreover, the
guarantee is relative to the key discipline: if the key does not identify the entity (the
same patient recorded under two keys), a split can separate rows that belong together,
and every property proved here holds of the split as given.

\paragraph{The cost of the model.}
Using the guarantee means adopting the whole model: key-indexed bags of rows, explicit
key discipline, and a restricted operation set.  This is far from the practice of
dataframe libraries, where keys are implicit and many operations depend on row order.
Order-dependent operations are not primitives of this paper; they are expressible only as
whole-bag computations that sort inside a fiber map (Remark~\ref{rem:window}).  Promote
and demote are defined only for a component with a finite domain
(Definition~\ref{def:keymoves}).  Identifiers, strings and timestamps have infinite
domains, so grouping by such a column is modeled only after restricting it to the finite
set of values that occur; we have not stated the key moves for finitely supported tables
over an infinite domain.

\paragraph{Joins.}
Binary joins are settled only for the inner and left join (Section~\ref{sec:binary}), and
only under aligned splits.  Alignment is a hypothesis about how the split was produced,
not something the algebra enforces.  The right and full outer joins are not treated.  The
classic leak, joining back statistics computed from the whole table, is refuted as a
theorem only for the mean (Proposition~\ref{prop:leak}); reading every such composite as
a join against an unaligned reference is an informal argument.  Conversely, closure under
composition (Theorem~\ref{thm:comp}) covers sequential pipelines only.  A pipeline that
forks a table and joins the two branches back, $T \mapsto \opinner(f\,T, g\,T)$, has no
composition rule here, even when $f$ and $g$ are split safe; we expect one to follow from
the aligned diagonal law, but we have not stated or mechanized it.

\paragraph{Scope of the evidence.}
The mechanization verifies the properties of the model; it does not verify that a given
pipeline in a given language conforms to the model.  The near-term use is therefore
indirect: linters, pipeline type checkers and query planners can encode the classification
of Table~\ref{tab:classification}.  A prototype type checker exists
(Section~\ref{sec:mech}), but the approach has not been demonstrated on pipelines at
scale.

\section*{Acknowledgment}
\noindent The authors used Claude Code (Anthropic) as an assistant throughout: for
drafting and revising this text from the formal development, for proving several of the
lemmas under the authors' direction, and for adversarial reviews of the design.  Every
definition, statement, proof and sentence produced with its help was reviewed and
revised by the authors, and every proof is independently checked by Lean.  The authors
take full responsibility for the contents of this paper, and the ideas in it, their
selection and their presentation are the authors' own and intentional.

\bibliographystyle{alphaurl}
\bibliography{references}

\end{document}